\documentclass[aps,prl,10pt,twocolumn,superscriptaddress,floatfix]{revtex4-2}
\usepackage[utf8]{inputenc}
\usepackage[english]{babel}
\usepackage{amsmath, amssymb, amsfonts, braket, amsthm}
\usepackage{soul}
\usepackage{graphicx}
\usepackage{xcolor}
\usepackage{bm}
\usepackage{appendix}
\usepackage[hidelinks]{hyperref}
\usepackage{siunitx}
\usepackage{bbold}
\usepackage[normalem]{ulem}
\usepackage{tikz}
\usepackage{quantikz}

\newcommand{\nrm}[1]{\lVert #1\rVert}

\newcommand{\id}{\mathbb{1}}

\newcommand{\Fcond}{F_{\rm cond}}
\newcommand{\Fclick}{F_{\rm click}}

\begin{document}
\title{Quantum Stroboscopic Sensing with Postselection at an Exceptional Point}
\author{Banashree Baishya}
\email{banashreeb@cmi.ac.in}
\affiliation{Chennai Mathematical Institute, H1, SIPCOT IT Park, Siruseri, Kelambakkam 603103, India}
\author{Sangkha Borah}
\email{sangkha.borah@phy.iith.ac.in}
\affiliation{Department of Physics, Indian Institute of Technology Hyderabad,
Kandi, Sangareddy 502284, Telangana, India}
\author{Bijita Sarma}
\email{bijita@cmi.ac.in}
\affiliation{Chennai Mathematical Institute, H1, SIPCOT IT Park, Siruseri, Kelambakkam 603103, India}
\date{\today}

\begin{abstract}
Exceptional points exhibit divergent spectral susceptibility, yet their implications for quantum sensing remain elusive. We demonstrate that their Jordan structure provides a distinct mechanism for metrological enhancement through coherent temporal accumulation. We prove that finite quantum circuits exhibit an analytic response to perturbations, despite the nonanalytic eigenvalue splitting. By introducing a coherent reference into a stroboscopic sensing protocol, we obtain a quartic scaling of the postselected quantum Fisher information with interrogation time, compared with the quadratic scaling of unitary sensors. We further identify a finite-time crossover that reconciles divergent spectral susceptibility with bounded dynamical response and establish the precision limits imposed by postselection.
\end{abstract}

\maketitle

Can an exceptional point (EP) make a sensor more precise?
EPs of non-Hermitian (NH) systems, where eigenvalues and
eigenvectors coalesce
\cite{Kato1966,Heiss2012,ElGanainy2018,Ashida2020,Miri2019,Ozdemir2019},
have attracted considerable interest in sensing because their
eigenvalue splitting exhibits a square-root dependence on a small
perturbation $\delta$, giving rise to a divergent spectral
susceptibility \cite{Wiersig2014}.
This property has been exploited in optical experiments to detect
small changes in frequency or coupling
\cite{Liu2016,Chen2017,Hodaei2017,Wiersig2020}.
However, the coalescence of eigenvectors also leads to enhanced
noise, characterized by the Petermann factor
\cite{Petermann1979,Berry2003}, which compensates for the enhanced
spectral response and limits the attainable precision in
quantum-limited local measurements
\cite{Lau2018,Zhang2019,Langbein2018,Chen2019,Wang2020,Loughlin2024}.
Beyond spectral measurements, NH lattices have opened alternative
avenues for enhanced sensing through intersite propagation and
boundary sensitivity
\cite{Bergholtz2021,McDonald2020,Budich2020}.

Beyond its singular spectral response, an EP exhibits distinctive
dynamics governed by the Jordan structure of the Hamiltonian.
The nilpotent part of the Hamiltonian gives rise to a polynomial
time dependence of the propagator, enabling coherent accumulation
of amplitudes along the Jordan chain. Can this dynamical feature
be harnessed for enhanced sensing without resolving the eigenvalue
splitting? In quantum metrology, the quantum Fisher information
(QFI) bounds the attainable precision through the quantum
Cram\'er--Rao inequality \cite{Braunstein1994,Paris2009}.
For $T$ coherent applications of a parameter-dependent unitary
gate, the QFI scales at most as $T^2$
\cite{Giovannetti2004,Giovannetti2011,Degen2017}.
Here, we investigate whether the Jordan dynamics at an EP can
yield a stronger temporal scaling of the QFI in a postselected
quantum circuit.

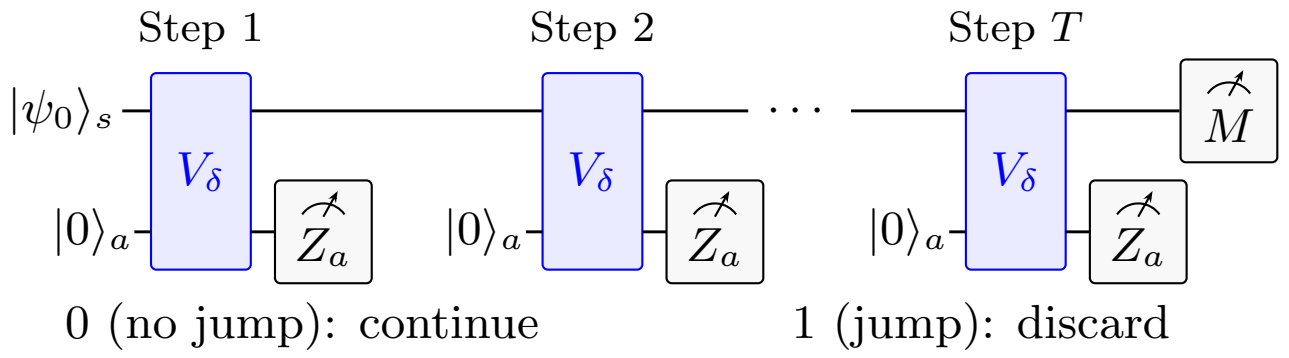
\begin{figure}[t]
    \centering
\colorlet{ep}{blue}
\begin{tikzpicture}[x=1cm,y=1cm,font=\small,
  wire/.style={line width=.55pt},
  gate/.style={draw=ep,fill=ep!8,rounded corners=1pt,minimum width=6.6mm,
    minimum height=13mm,text=ep,inner sep=0pt},
  meter/.style={draw,fill=black!3,rounded corners=1pt,minimum width=6.4mm,
    minimum height=6.8mm,inner sep=0pt}]
\node[anchor=east,inner sep=1pt] (in) at (.83,-.92) {$|\psi_0\rangle_s$};
\newcommand{\readmeter}[2]{
  \begin{scope}[shift={(#1,#2)}]
    \draw[line width=.4pt] (-.14,.035) arc[start angle=145,end angle=35,radius=.171];
    \draw[-{Stealth[length=.75mm]},line width=.4pt] (0,.02)--(.095,.19);
  \end{scope}}
\node[meter] (out) at (8.15,-.92) {};
\node at (8.15,-1.02) {$M$};
\readmeter{8.15}{-.84}
\draw[wire] (in.east)--(4.97,-.92) (5.65,-.92)--(out.west);
\node at (5.31,-.92) {$\cdots$};
\foreach \x/\t in {1.35/1,3.94/2,6.74/T}{
  \node[font=\footnotesize] at (\x,-.39) {Step $\t$};
  \node[gate] at (\x,-1.32) {$V_\delta$};
  \node[anchor=east,inner sep=0pt] at (\x-.44,-1.72) {$|0\rangle_a$};
  \draw[wire] (\x-.44,-1.72)--(\x-.33,-1.72)
             (\x+.33,-1.72)--(\x+.53,-1.72);
  \node[meter] at (\x+.81,-1.72) {};
  \node at (\x+.81,-1.82) {$Z_a$};
  \readmeter{\x+.81}{-1.64}
}
\node at (2.02,-2.34) {$0$ (no jump): continue};
\node at (6.51,-2.34) {$1$ (jump): discard};
\end{tikzpicture}
    \caption{Ancilla-assisted stroboscopic implementation, where repeated successful measurements herald the effective nonunitary evolution. At each step, the unitary dilation $V_\delta$ couples the sensor to an ancilla prepared in $|0\rangle_a$. The ancilla is measured in the computational basis ($Z_a$). Outcome $0$ heralds a no-jump step, while outcome $1$ terminates the trial. The probability of obtaining $T$ consecutive zeros is the survival probability $p_T$. The final measurement $M$ probes the conditional
sensor state on surviving trials.}
    \label{fig:circuit}
\end{figure}

We first establish that finite-depth quantum circuits generated
by an analytic Hamiltonian exhibit an analytic response to
perturbations despite the nonanalytic eigenvalue splitting at
an EP [Theorem~1, Supplemental Material (SM)].
We then introduce a stroboscopic sensing protocol in which repeated
applications of a nonunitary gate are heralded by ancillary
measurements (Fig.~\ref{fig:circuit}).
At a second-order EP, the derivative of the propagator with
respect to the perturbation grows cubically with the interrogation
time. Nevertheless, the conditional QFI of a single qubit retains
a quadratic scaling, as normalization removes the dominant
amplitude response. By introducing a reference level decoupled
from the perturbation, we convert this amplitude response into
an observable change in the normalized state, yielding a quartic
scaling of the conditional QFI for an initial state supported
on the coalesced eigenstate and the reference level.

Away from the EP, we identify a finite-time crossover between
the Jordan-dominated dynamical regime and the eigenstate-dominated
regime, revealing how finite interrogation times regularize the
divergent eigenstate susceptibility. Accounting for the survival
statistics and the probability of postselection
\cite{Tanaka2013,Naikoo2023,Combes2014}, we establish that the
information per attempted sequence remains bounded by the QFI
of the full system--ancilla evolution
\cite{Ding2023,Zeng2025,Yang2024}, despite the concentration of
metrological information in rare measurement outcomes
\cite{ArvidssonShukur2020,Zhong2024}.
Recent experimental demonstrations of coherent NH dynamics in
nitrogen-vacancy centers and superconducting circuits
\cite{Naghiloo2019,Wu2019,Chen2021,Dogra2021}, together with
reported sensing enhancements in postselected NH systems
\cite{Yu2020}, provide promising platforms for the experimental
realization of our protocol. Advances in fast quantum gates and
ancilla-based superconducting architectures
\cite{PhysRevApplied.23.014015,ts1j-nfg1, kartikeya2026basis} offer relevant building
blocks for its stroboscopic implementation.

We consider a qubit governed by the NH
Hamiltonian $H(\delta)=(J+\delta)X+i\Gamma Z$,
where $X$ and $Z$ are Pauli matrices, $J>0$ denotes the coupling
between the two levels, and $\Gamma$ characterizes the balanced
gain and loss. Our objective is to estimate a small perturbation
$\delta$ to the coupling $J$. The eigenvalues of the Hamiltonian
are $\pm\omega$, where $\omega^2=(J+\delta)^2-\Gamma^2$.
At $\Gamma=J$, the unperturbed system lies at a second-order EP,
where both eigenvalues and their corresponding eigenvectors
coalesce.

To probe the response of the system to $\delta$, we implement
the NH dynamics through a sequence of discrete
evolution steps, each of unit duration. The effective propagator
for a single step is
$G(\delta)=e^{-iH(\delta)}$.
Each step is realized by coupling the sensor to an ancillary
qubit, followed by a measurement of the ancilla in the
computational basis (Fig.~\ref{fig:circuit}). We retain only
those trajectories for which the ancilla is found in
$|0\rangle_a$ at every step, corresponding to the no-jump
evolution of a monitored quantum system \cite{Dalibard1992, PhysRevLett.127.190403, PhysRevResearch.4.033207, PhysRevLett.131.210803, sarma2024precision}.

Since $H^2=\omega^2\id$, the propagator after $T$ consecutive
steps can be expressed as
$e^{-iTH}=f(\omega^2T^2)\,\id-iT\,g(\omega^2T^2)\,H$,
where $f(x)=\cos\sqrt{x}$ and
$g(x)=\sin\sqrt{x}/\sqrt{x}$. Although the eigenvalue splitting
exhibits a square-root dependence on $\delta$ near the EP, both
functions admit power series expansions in integer powers of
$\omega^2$. Consequently, the propagator remains analytic in
$\delta$ for any finite interrogation time.

At the EP, the Hamiltonian $H_0=J(X+iZ)$ satisfies $H_0^2=0$,
and the propagator reduces to $e^{-iTH_0}=\id-iTH_0$. To
elucidate the physical origin of this linear time dependence,
we introduce the orthonormal basis
$|r\rangle=\tfrac{1}{\sqrt{2}}(1,-i)^{\mathsf T},\ 
|j\rangle=\tfrac{1}{\sqrt{2}}(1,i)^{\mathsf T}$,
where $|r\rangle$ is the coalesced eigenstate and $|j\rangle$
is the associated generalized eigenstate. Together, they form
a Jordan chain satisfying $H_0|r\rangle=0$ and
$H_0|j\rangle=2iJ|r\rangle$. Thus, while $|r\rangle$ remains
stationary under the unperturbed evolution, an initial state
$|j\rangle$ evolves into $|j\rangle+2JT|r\rangle$. This
coherent accumulation of amplitude in $|r\rangle$ underlies
the enhanced dynamical response explored below. We consider
a family of initial states of the form
$|\psi_0\rangle_s=a|r\rangle+ib|j\rangle,\ 
a,b\in\mathbb{R},\ a^2+b^2=1$,
where $b^2$ denotes the initial population of the generalized
eigenstate.

A non-unitary gate cannot be applied on unitary hardware directly, so we dilate it with an ancilla \cite{Hu2020,Gaikwad2022}. The dilated gate uses the contraction $\tilde G=G/\sigma$ with $\sigma=\eta\sigma_0$, where $\sigma_0$ is the operator norm of $G$ at the EP and $\eta>1$. The value $\sigma_0$ itself is the smallest allowed at $\delta=0$, but the dilation is then not differentiable in $\delta$ there, and it fails for $\delta<0$. A constant $\sigma$ slightly above $\sup\|G\|$ over the sensing interval avoids both problems. All numbers in this Letter use $\eta=1.05$. The conditional state is the same for any $\sigma$. After $T$ steps with no jump,
\begin{equation}
|\hat\psi_T\rangle=\frac{|\psi_T\rangle}{\nrm{\psi_T}},\quad
|\psi_T\rangle=e^{-iTH}|\psi_0\rangle_s,\quad
p_T=\frac{\nrm{\psi_T}^2}{\sigma^{2T}} .
\label{eq:cond}
\end{equation}
We study two quantities (see Fig.~\ref{fig:circuit}): the QFI $\Fcond$ of the surviving state, and the classical Fisher information $\Fclick=(\partial_\delta p_T)^2/[p_T(1{-}p_T)]$ of the click, the event that the trial survives all $T$ steps \cite{Zhong2024}. The derivative of the $T$ step propagator at the EP is
\begin{equation}
\partial_\delta e^{-iTH}\big|_{\rm EP}=-JT^2\,\id+\frac{iJT^3}{3}H_0-iTX .
\label{eq:dburst}
\end{equation}
It follows from the Duhamel integral, with $\int_0^T s(T{-}s)\,ds=T^3/6$ (SM, Sec.~S3).

The origin of the three different powers of $T$ can be seen directly in the EP. In the absence of a perturbation the state propagates for a time $t$ as $\id-itH_0$. An infinitesimal change in the coupling inserts $X$ at some time $t$ in the sequence. The qubit evolves for a time $t$ before that insertion and for $T-t$ afterwards, with time measured in units of one gate. The term that contains $H_0$ on both sides of $X$ has weight $t(T-t)$. Integrating this weight gives the cubic term in Eq.~\eqref{eq:dburst}. It survives because $X$ transfers amplitude back into the state on which $H_0$ can act a second time. Even one qubit can therefore have a large derivative at fixed nonzero $T$, with no singularity in $\delta$.

\begin{figure*}[t!]
\centering
\includegraphics[width=\textwidth]{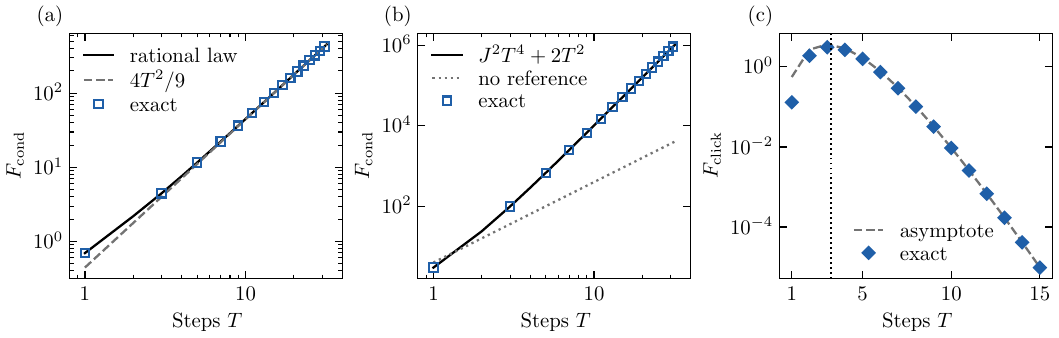}
\caption{Fisher information of the postselected stroboscopic sequence at the EP ($J=\Gamma=1$). (a)~State channel of one qubit with input $a=0.6$, $b=0.8$: exact $F_{\rm cond}$ (squares), the exact rational law of SM Sec.~S3 (solid), and its limit $4T^{2}/9$ (dashed). (b)~Balanced reference input $a^2=s^2=\tfrac12$, $b=0$: exact $F_{\rm cond}$ (squares) and $J^2T^4+2T^2$ of Eq.~\eqref{eq:T4} (solid). The dotted line is the qubit input $|r\rangle$ without the reference, $F_{\rm cond}=4T^2$. (c)~Click channel for the input of (a): exact $F_{\rm click}$ (diamonds), the asymptote $\tfrac{4}{9}J^{2}T^{4}p_T/(1-p_T)$ (dashed), and the envelope estimate $T^{*}\approx3.23$ of Eq.~\eqref{eq:Fclick} (dotted). Panel (c) uses $\sigma=1.05\,\sigma_0$.}
\label{fig:main_results}
\end{figure*}

The QFI measures how fast the direction of the surviving state changes with $\delta$. At the EP the unnormalized state has components $(a+2iJTb,ib)$ in the basis $\{|r\rangle,|j\rangle\}$. For fixed $b\ne0$ its leading component therefore grows as $T$. The largest term in its derivative grows as $T^3$ along the same direction. Normalizing the state removes this leading change in amplitude. The remaining change in direction gives
\begin{equation}
 \lim_{T\to\infty}\frac{\Fcond^{(2)}(T)}{T^2}=\frac49 .
 \label{eq:Fexact}
\end{equation}
The coefficient is the same for every fixed nonzero $b$. The exact finite-$T$ expression is given in Sec.~S3 of the SM and plotted in Fig.~\ref{fig:main_results}(a). For the eigenvector input $b=0$ one obtains $4T^2$ instead.

There is a simple way to see which part of this derivative a final qubit measurement can detect. For an unnormalized state $|v\rangle$ and $|v'\rangle=\partial_\delta|v\rangle$, the pure state QFI is
\begin{equation}
 \Fcond=4\frac{\|v\|^2\|v'\|^2-|\langle v|v'\rangle|^2}{\|v\|^4}.
\end{equation}
A change parallel to $|v\rangle$ cancels from the numerator. For an input in the eigenvector $|r\rangle$ the unperturbed state stays fixed, and the perturbation gives it a component along $|j\rangle$ proportional to $T$. For any fixed $b\ne0$, amplitude is already moving from $|j\rangle$ to $|r\rangle$ during the sequence. The two cases have the same power of $T$ but different coefficients. In particular, the large-$T$ result for fixed $b$ cannot be continued to $b=0$.

To retain the amplitude response in the normalized state, we introduce a reference level $|\Sigma\rangle$ decoupled from the perturbation. The minimal realization is a qutrit described by,
$G_3(\delta)=P_\Sigma+e^{-iH(\delta)}P_2$, with $|\Psi_0\rangle_s=s|\Sigma\rangle+a|r\rangle+ib|j\rangle$, $s^2+a^2+b^2=1$, $P_\Sigma=|\Sigma\rangle\langle\Sigma|$ and $P_2=\id_3-P_\Sigma$. For $b\ne0$,
$\frac{\Fcond^{(3)}}{T^2}\xrightarrow{T\to\infty}\frac49+\frac{s^2}{9b^2}$, and for $b=0$ the exact result is $\Fcond^{(3)}=4T^2a^2(J^2T^2s^2+1)$. The balanced input $a^2=s^2=\tfrac12$ gives
\begin{equation}
\Fcond^{(3)}(T)=J^2T^4+2T^2 .
\label{eq:T4}
\end{equation}
For comparison, the same input with a unitary gate ($\Gamma=0$) gives $2T^2$, and a qubit alone at most $4T^2$. Two qubits, or a qubit coupled to an external system, give the same result as Eq.~\eqref{eq:T4}. The dilation ancilla cannot serve as the reference, because it is reset at every step \cite{ArvidssonShukur2020,Zhong2024,Yang2024} (SM, Sec.~S3).

Figure~\ref{fig:main_results}(b) shows the separation of the two powers as the sequence length increases, compared with $4T^2$ for the qubit input $|r\rangle$ without the reference. The balanced reference input gives an especially direct measurement. At zero perturbation both $|r\rangle$ and $|\Sigma\rangle$ return to themselves. After a small change in $\delta$, the amplitude of $|r\rangle$ changes to first order by $-JT^2\delta$ relative to its initial value. The reference amplitude stays fixed. The two levels started with equal weight, so even after normalization this relative change shifts their measured populations. The square of that slope accounts for the quartic term in Eq.~\eqref{eq:T4}. The remaining quadratic term comes from amplitude transferred to $|j\rangle$. A qubit left in a separate product state cannot make this measurement: the reference must be a level of the same postselected system. For $b=0$ the coherence between the two levels is not needed, because an incoherent mixture of $|\Sigma\rangle$ and $|r\rangle$ with the same weights gives the same $\Fcond^{(3)}$. For $b\ne0$ the coherent superposition can raise $\Fcond^{(3)}$ by a few tens of percent at finite $T$.

At the EP, $G_0\equiv G(0)=e^{-iH_0}=\id-iH_0$ because $H_0$ is nilpotent. Then $G_0^\dagger G_0=(1{+}2J^2)\id+2JZ+2J^2Y$, whose larger eigenvalue is a perfect square. The largest singular value of $G_0$, which is the factor by which one step stretches a state, is
\begin{equation}
\sigma_0=J+\sqrt{1+J^2},\qquad \ln\sigma_0=\mathrm{arcsinh}\,J .
\end{equation}
With $\sigma=\eta\sigma_0$ one has $\ln\sigma=\mathrm{arcsinh}\,J+\ln\eta$. For $b\neq0$ the log norm responds as
\begin{equation}
\partial_\delta\ln\nrm{\psi_T}^2=-\tfrac23JT^2\,[1+\mathcal O(1/T^2)].
\label{eq:lognorm}
\end{equation}
The sign is negative because increasing $\delta$ moves the system toward the oscillatory phase. At $b=0$ the slope is $-2JT^2$ instead, so the limits $T\to\infty$ and $b\to0$ do not commute here either. Since $\partial_\delta p_T=p_T\,\partial_\delta\ln p_T$,
\begin{equation}
\Fclick\sim\frac49J^2T^4\,\frac{p_T}{1-p_T},\qquad T^*\simeq\frac{3}{\ln\sigma},
\label{eq:Fclick}
\end{equation}
where $T^*$ estimates the depth of the maximum from the large-$T$ envelope of $\Fclick$. Figure~\ref{fig:main_results}(c) shows the resulting maximum. For $J=1$ and $\eta=1.05$ the estimate is $T^*=3.23$ and the exact maximum over integer depths is at $T=3$, where $p_T=0.091$ and $\Fclick=3.06$. Beyond it, the loss of surviving trials outweighs the increase in their response.

\begin{figure}[t!]
\centering
\includegraphics[width=\columnwidth]{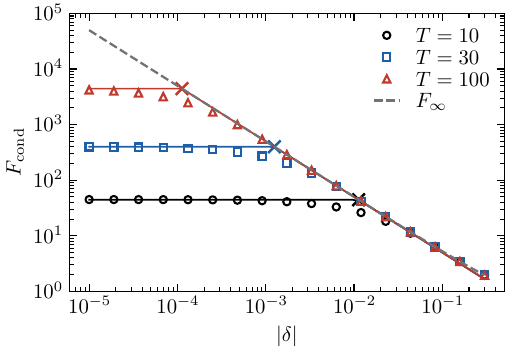}
\caption{Conditional QFI of a surviving qubit on the amplifying side ($\delta<0$, $J=\Gamma=1$) for the input of Fig.~\ref{fig:main_results}(a). Symbols give the exact result at finite depth $T$, and solid lines give the estimate of Eq.~\eqref{eq:min}. Crosses mark the crossover $|\delta_\times|=9/(8JT^2)$. The dashed curve is the eigenstate limit $F_\infty=1/[\Gamma^2-(J+\delta)^2]$. Increasing $T$ raises the plateau and moves its edge towards the EP.}
\label{fig:conditional-crossover}
\end{figure}

A higher order EP can give a larger response in the survival record. At an EP of order $n$, the gate acts on a chain of $n$ states. The perturbation must connect the two ends of this chain, and the resulting amplitude must change the norm to first order. For an input with weight on the last state of the chain, the logarithmic slope of the survival probability can then grow as $T^n$, and its Fisher information carries a factor $T^{2n}p_T/(1-p_T)$. The QFI of the surviving state then grows as $T^{2(n-1)}$ even without a reference level, which exceeds the $T^2$ of unitary gates from $n=3$ on. We find both laws in exact numerics for $n\le5$ (SM, Sec.~S5 and Fig.~S2). Their prefactors fall quickly with $n$, and the success probability falls faster, so for the inputs we studied the information per attempt is largest at $n=2$. Such a chain can be stored in the single excitation states of $n$ qubits. Power laws for multimode bosonic EP sensors have also been studied using the QFI \cite{Liu2024EPscaling}. Increasing the number of independent qubits leaves the power of $T$ unchanged.

The Petermann factor $K$ measures how parallel the eigenvectors are. The stroboscopic propagator $e^{-iTH}$ is an entire function of $H$, so it has the same eigenvectors $|v_\pm\rangle$ as $H$ and changes only the eigenvalues, $e^{-iTH}|v_\pm\rangle=e^{\mp iT\omega}|v_\pm\rangle$. Hence
\begin{equation}
K_{\rm strob}(T)=\frac{1}{1-|\langle v_+|v_-\rangle|^2}\simeq\frac{J}{2|\delta|}\quad\text{for every }T,
\label{eq:K}
\end{equation}
for the modes inherited from $H$ (SM, Sec.~S6). This overlap describes the geometry of the spectral modes. The noise of the survival record is set by its binomial statistics. The two terms in $\partial_\delta e^{-iTH}$ that separately grow as $1/\delta$ cancel, leaving the finite response in Eq.~\eqref{eq:dburst}. The cost appears in the success probability. At the EP, Eq.~\eqref{eq:cond} gives $p_T=(1+4J^2T^2 b^2)\sigma^{-2T}$ for the qubit input state. Even with the polynomial prefactor, long sequences rarely survive.

On the amplifying side ($\Gamma>J{+}\delta$, that is $\delta<0$ at $\Gamma=J$), the two eigenvalues have different imaginary parts, one eigenvector grows faster, and the state converges to it. Near the EP its QFI approaches $F_\infty\simeq1/(2J|\delta|)$. At finite $T$ the state has not yet converged, and
\begin{equation}
F(T,\delta)\approx\min\Big[\tfrac49T^2,\ \tfrac{1}{2J|\delta|}\Big],\qquad |\delta_\times|=\frac{9}{8JT^2}.
\label{eq:min}
\end{equation}
The estimate is exact only in order of magnitude: at the crossover the exact value is about $0.6$ of the right-hand side. This joins the divergent response of Refs.~\cite{Wiersig2014,Wiersig2020} to the bounded response of Refs.~\cite{Langbein2018,Lau2018,Loughlin2024}. On the oscillatory side ($\delta>0$) the stroboscopic sequence is a postselected Ramsey interferometer \cite{Ramsey1950}, and the QFI envelope over dark fringes reaches $F^*\sim T^6$ (SM, Sec.~S6). This needs a working point $\delta_0\simeq\pi^2/(2T^2)$ that moves toward the EP as $T$ grows; at a fixed working point the QFI grows only as $T^2$, and the survival probability at the fringe is very small.

Figure~\ref{fig:conditional-crossover} shows how to distinguish the two limits. At fixed detuning, increasing $T$ first raises the QFI. Once $T\sqrt{\Gamma^2-(J+\delta)^2}$ is large, the growing mode dominates and the curves approach the same eigenstate value, $1/[\Gamma^2-(J+\delta)^2]$. This limit requires an input with overlap on the growing mode. The change between the two regimes is smooth.

To compare sensors at the same number of attempts, we count both the binary survival record and the final measurement made on each survivor. Then the information per attempted sequence obeys
\begin{equation}
F_{\rm ret}=\Fclick+p_T\Fcond\le F_{\rm accessible}\le F_{\rm dil}\lesssim cT^2 .
\label{eq:resource-bound}
\end{equation}
Here $F_{\rm accessible}$ includes the failed runs and $F_{\rm dil}$ is the information of the full unitary process, the qubit together with the ancilla. For a smooth dilation with a bounded generator per step, the full information grows at most quadratically in $T$, with $c=4\sup_\delta\|\partial_\delta W\|^2$ for the dilated unitary step $W$ (derived in SM, Sec.~S7). This requires $\sigma>\sigma_0$, since at $\sigma_0$ the norm of $\partial_\delta W$ diverges as $\delta\to0$. For $\eta=1.05$ and $J=\Gamma=1$, $c\simeq3.95$. Independent sensors add their information (SM, Sec.~S5).

For $\nu$ independent attempts one expects $\nu p_T$ final qubit readouts. An optimal final measurement can extract $\Fcond$ from each surviving qubit. Counting the failed attempts as well gives the additional information $\nu\Fclick$ in the binary record \cite{Combes2014}. The corresponding bound on the local variance of an unbiased estimator is $1/(\nu F_{\rm ret})$. If one also resolves the time of the first jump, the failed attempts have a richer record than the single binary outcome considered here. Equation~\eqref{eq:resource-bound} allows for such measurements through $F_{\rm accessible}$, but $\Fclick$ and $F_{\rm ret}$ do not include the jump times.

For a qubit the final measurement has a simple geometric construction. At the working point let $|u\rangle$ be the predicted surviving state. Subtract the component of $\partial_\delta|u\rangle$ parallel to $|u\rangle$ and normalize the remainder to obtain $|w\rangle$. Measuring in the basis $(|u\rangle\pm|w\rangle)/\sqrt{2}$ gives two equally likely outcomes there. A small change in $\delta$ shifts their probabilities in opposite directions. Their difference measures the change of direction that enters Eq.~\eqref{eq:Fexact}. The ancilla supplies the survival count regardless of the basis chosen for this last measurement.

One can also estimate the cost in interrogation time when an attempt is stopped at the first failure. Let $p_t$ be the probability of reaching the end of step $t$, with $p_0=1$. The expected number of gate applications in one attempt is $\sum_{t=0}^{T-1}p_t$, because step $t+1$ is used only if the first $t$ steps succeed. For the qubit at the EP this sum stays finite even as $T$ increases, whereas the mean number of attempts for one successful readout, $1/p_T$, grows exponentially. Reporting these two counts would allow a measurement with a costly final readout to be compared with one limited by the time spent preparing and evolving the qubits.

The simplest test uses one data qubit and an ancilla that flags each successful gate. Measuring the fraction of runs with no jump and the final populations at several nearby couplings gives the two responses independently. Adding a reference level tests whether the amplitude that would otherwise enter only the survival record can be read out in the final state. The useful sequence length then depends on which record the experiment can read most accurately and on how many trials it can prepare.

In conclusion, we have developed a dynamical mechanism for EP sensing rooted in the coherent accumulation of amplitudes along the Jordan chain rather than in divergent spectral susceptibility. Introducing a reference level converts the enhanced amplitude response into an observable change in the normalized quantum state, yielding a quartic scaling of the conditional QFI with interrogation time. The finite-time crossover reconciles divergent eigenstate susceptibility with the regularity of quantum dynamics, while accounting for the postselection probability establishes the fundamental limits of the achievable precision. Our results establish reference-assisted Jordan-chain dynamics as a mechanism for concentrating metrological information in postselected quantum states, opening a route toward exploiting NH dynamics for quantum sensing on programmable quantum hardware.

\section*{Acknowledgements}
  The authors thank Franco Nori and Ronak Soni for useful discussions. BB and BS acknowledge research fellowships from the Infosys Foundation. SB acknowledges seed grant funding from IIT Hyderabad.   
  
\bibliography{references}

\end{document}


\title{Supplemental Material: Quantum Stroboscopic Sensing with Postselection at an Exceptional Point}
\author{Banashree Baishya}
\email{banashreeb@cmi.ac.in}
\affiliation{Chennai Mathematical Institute, H1, SIPCOT IT Park, Siruseri, Kelambakkam 603103, India}
\author{Sangkha Borah}
\email{sangkha.borah@phy.iith.ac.in}
\affiliation{Department of Physics, Indian Institute of Technology Hyderabad,
Kandi, Sangareddy 502284, Telangana, India}
\author{Bijita Sarma}
\email{bijita@cmi.ac.in}
\affiliation{Chennai Mathematical Institute, H1, SIPCOT IT Park, Siruseri, Kelambakkam 603103, India}
\date{\today}

\maketitle

\section{Background}
\label{sm:primer}
The doublet system Hamiltonian considered is
\begin{equation}
H(\delta)=(J{+}\delta)X+i\Gamma Z=\begin{pmatrix}i\Gamma&J+\delta\\J+\delta&-i\Gamma\end{pmatrix}.
\label{eq:primer-H}
\end{equation}
It is parity-time symmetric, with gain $+\Gamma$ on one level and loss $-\Gamma$ on the other. Its eigenvalues are $\pm\omega$ with 
\begin{equation}
\omega^{2}=(J{+}\delta)^{2}-\Gamma^{2}.
\end{equation}
\noindent For $|J+\delta|>\Gamma$, the eigenvalues are real,
and the resulting dynamics is oscillatory.
For $|J+\delta|<\Gamma$, the eigenvalues are purely
imaginary, leading to exponential amplification and
attenuation of the corresponding eigenmodes.
At $\Gamma=J$ and $\delta=0$, which is the exceptional point (EP), the eigenvalues and eigenvectors coalesce, and the Jordan
structure of the Hamiltonian gives rise to polynomial
rather than oscillatory or exponential time dependence. There $H_{0}=J(X+iZ)$ is nonzero but $H_{0}^{2}=0$, so it has a single eigenvector and a Jordan chain of length two. Introductions to non-Hermitian dynamics and EP's can be found in Refs.~\cite{Kato1966,Heiss2012,ElGanainy2018,Ashida2020,Miri2019,Ozdemir2019,Bergholtz2021}. Near the EP the eigenvalues split as $\omega\simeq\sqrt{2J\delta}$, and the Petermann factor grows as $K\simeq J/2|\delta|$. Section~\ref{sm:petermann} shows how the two divergences cancel in the propagator.

Both the stroboscopic sensor and the scrambling example of Sec.~\ref{sm:scrambling} use the gate $e^{-iH}$, which is the no jump evolution of the non-Hermitian Hamiltonian $H$ for one time step. We call a sequence of $T$ such gates, each followed by an ancilla flag read at equally spaced times, a stroboscopic sequence.

For a family of normalized states $\hat\psi(\delta)$, the quantum Fisher information (QFI) \cite{Braunstein1994,Paris2009,Giovannetti2011} is 
\begin{equation}
F=4(\langle\partial\hat\psi|\partial\hat\psi\rangle-|\langle\hat\psi|\partial\hat\psi\rangle|^{2}).
\end{equation}
\noindent  It measures how fast the \emph{ray}, that is the state up to a scalar factor, changes with $\delta$. Writing the state as $\hat\psi=\psi/\nrm{\psi}$ with an unnormalized $\psi$, this becomes
\begin{equation}
F=4\,\frac{\langle\partial\psi|\partial\psi\rangle\,\langle\psi|\psi\rangle-|\langle\psi|\partial\psi\rangle|^{2}}{\langle\psi|\psi\rangle^{2}}.
\label{eq:qfi-gram}
\end{equation}
The numerator is the squared area of the parallelogram spanned by $\psi$ and $\partial\psi$. A part of $\partial\psi$ along $\psi$ adds nothing to this area. With a real coefficient it changes only the norm, and with an imaginary coefficient it changes only the global phase. Either way it carries no information in the ray. (The area is the complex Gram determinant of two vectors of $\mathbb C^{2}$, not the real area in $\mathbb R^{4}$.)

In the stroboscopic sequence a trial survives with probability $p_T=\nrm{\psi_T}^{2}\sigma^{-2T}$, where $\psi_T$ is the unnormalized survivor and $\sigma=\eta\sigma_0$ is a fixed constant defined in Sec.~\ref{sm:burst}. Two kinds of information are available. The survival probability depends on $\delta$, and this is the \emph{click channel}. The normalized survivor depends on $\delta$, and this is the \emph{state channel}. They are computed separately and combined at the end. Postselection can concentrate Fisher information into the surviving trials \cite{Tanaka2013,ArvidssonShukur2020}.

\section{Finite response at fixed depth}
\label{sm:scrambling}

This section proves Theorem~\ref{thm:analytic}, which the Letter uses. We first show how the divergence of the eigenvalue response cancels for one gate. The theorem then extends the result to any finite circuit. We illustrate it with the stroboscopic sequence of the Letter and with the gate placed inside a scrambling circuit, which serves here only as one more example system.

\subsection{The gate and the cancellation of the divergence}

The usual argument for EP sensing differentiates the eigenvalues. A circuit, however, applies the matrix exponential, and the derivative of a matrix depends on its eigenvectors as well as on its eigenvalues. Below we show that the two contributions are each large, equal in size and opposite in sign, so that their sum is a fixed finite matrix.

Since $X^{2}=Z^{2}=\id$ and $\{X,Z\}=0$,
\begin{equation}
H^{2}=\omega^{2}\id,\qquad \omega^{2}=(J{+}\delta)^{2}-\Gamma^{2}.
\label{eq:Hsq}
\end{equation}
Even powers of $H$ are multiples of $\id$ and odd powers are multiples of $H$. Summing the series,
\begin{equation}
e^{-iH}=f(\omega^{2})\,\id-i\,g(\omega^{2})\,H,\qquad f(x)=\sum_{k\ge0}\frac{(-x)^{k}}{(2k)!},\quad g(x)=\sum_{k\ge0}\frac{(-x)^{k}}{(2k{+}1)!}.
\label{eq:sm-expH}
\end{equation}
Both functions are entire. For $x>0$ they equal $\cos\sqrt{x}$ and $\sin\sqrt{x}/\sqrt{x}$, but the square root never appears in the series. So every matrix element of the gate $e^{-iH(\delta)}$ is an entire function of $\delta$. Their values at the EP are $f(0)=g(0)=1$, $f'(0)=-\tfrac12$ and $g'(0)=-\tfrac16$.

The branch point of $\sqrt{x}$ belongs to the eigenvalues $\pm\omega$. The gate is built from $f$ and $g$ and contains no square root, so a quantity computed from the gate cannot show a $\delta^{-1/2}$ divergence.

With $d\omega^{2}/d\delta=2(J{+}\delta)$ and $\partial_\delta H=X$,
\begin{equation}
\partial_\delta e^{-iH}\Big|_{\rm EP}=-J\,\id+\tfrac{iJ}{3}H_{0}-iX .
\label{eq:sm-finite}
\end{equation}
The chain rule applied to Eq.~\eqref{eq:sm-expH} gives 
\begin{equation}
\partial_\delta e^{-iH}=2(J{+}\delta)\,[f'(\omega^{2})\,\id-i\,g'(\omega^{2})H]-i\,g(\omega^{2})X,
\end{equation}
\noindent  and at the EP the coefficients are read from the series. The result is a fixed matrix, with norm $1.535$ (operator) and $1.764$ (Frobenius) for $J=1$. This is Eq.~\eqref{eq:dburst} below at $T=1$.

For $\omega\neq0$, 
\begin{equation}
e^{-iH}=e^{-i\omega}P_{+}+e^{i\omega}P_{-}
\end{equation}
\noindent  with $P_{\pm}=\tfrac12(\id\pm H/\omega)$. Their norm is $\nrm{P_\pm}\simeq\sqrt{J/2\delta}$, which is the Petermann effect. Differentiating gives an eigenvalue term $A$ and an eigenvector term $B$,
\begin{align}
A&=-\omega'\Big(\sin\omega\,\id+i\cos\omega\,\frac{H}{\omega}\Big), &
B&=-i\sin\omega\Big(\frac{X}{\omega}-\frac{\omega'}{\omega^{2}}H\Big), &
\omega'&=\frac{J{+}\delta}{\omega}.
\end{align}
Near the EP, $A\simeq-i(J{+}\delta)H/\omega^{2}$ and $B\simeq i(J{+}\delta)H/\omega^{2}-iX$. Each grows as $\omega^{-2}\simeq1/(2J\delta)$, and they cancel. Using 
\begin{equation}
\cos\omega-\sin\omega/\omega=-\omega^{2}/3+\mathcal{O}(\omega^{4}),
\end{equation}
one finds
\begin{equation}
A+B=-i(J{+}\delta)\,\frac{\cos\omega-\sin\omega/\omega}{\omega^{2}}\,H-\omega'\sin\omega\,\id-i\,\frac{\sin\omega}{\omega}X\;\longrightarrow\;\text{Eq.~\eqref{eq:sm-finite}}.
\end{equation}
The term $A$ is the response of the eigenvalues. It is the part that the usual argument for EP sensing keeps. The term $B$ is the response of the eigenvectors, which is the Petermann contribution. A calculation that follows only the eigenvalues predicts a divergent response, while the full derivative is finite. The divergence of $A$ is real, but it is not observable, because the same operation moves the eigenvectors by an equal and opposite amount. Table~\ref{tab:AB} gives the norms. Central differences of $e^{-iH(\delta)}$ converge to Eq.~\eqref{eq:sm-finite}, and 
\begin{equation}
\nrm{e^{-iH(\delta)}-e^{-iH_0}}=1.5352\,\delta
\end{equation}
\noindent  from $\delta=10^{-4}$ down to $10^{-8}$ (the coefficient is $1.5367$ at $\delta=10^{-2}$), with no $\sqrt{\delta}$ behavior. The circuit multiplies $A+B$ by matrices that do not depend on $\delta$, so no later gate can bring the divergence back.

\begin{table}[h]
\centering
\begin{tabular}{cccc}
\toprule
$\delta$ & $\nrm{A}$ & $\nrm{B}$ & $\nrm{A+B}$\\
\midrule
$10^{-2}$ & $1.00\times10^{2}$ & $9.97\times10^{1}$ & $1.538$\\
$10^{-4}$ & $1.00\times10^{4}$ & $1.00\times10^{4}$ & $1.535$\\
$10^{-6}$ & $1.00\times10^{6}$ & $1.00\times10^{6}$ & $1.535$\\
\bottomrule
\end{tabular}
\caption{Eigenvalue term $A$, eigenvector term $B$ and their sum (operator norm, $J=\Gamma=1$). Both $\nrm{A}$ and $\nrm{B}$ grow as $1/\delta$. The last column is the norm of the derivative at $\delta$. The coefficients $1.5352$ and $1.5367$ in the text are secant slopes $\nrm{G(\delta)-G(0)}/\delta$, which differ slightly from it at finite $\delta$.}
\label{tab:AB}
\end{table}

\subsection{Theorem 1}

A circuit of finite depth applies the gate $T$ times, with fixed operations $A_k$ in between. For $W_\delta=U(\delta)A$ with a fixed $A$, the product rule gives
\begin{equation}
\partial_\delta W_\delta^{T}=\sum_{s=0}^{T-1}W_\delta^{\,T-1-s}\,(\partial_\delta U)\,A\,W_\delta^{\,s}.
\label{eq:sm-toggling}
\end{equation}
Here $W_\delta$ is one period of the circuit. Each term carries one insertion of the finite derivative of the gate. A large response at fixed depth can therefore arise only if the $T$ insertions add coherently, as they do in the stroboscopic sequence. No term can diverge.

\begin{theorem}[Finite response at fixed depth]
\label{thm:analytic}
Let $H(\delta)$ be a finite matrix analytic near $\delta=0$, let the $A_k$ be fixed operators and let $T$ be finite. Every component of
\[
 |\psi_T(\delta)\rangle=A_T e^{-iH(\delta)} A_{T-1}\cdots A_1 e^{-iH(\delta)} A_0|\psi_0\rangle
\]
is analytic there. For real $\delta$, conditional expectations and finite products of gate entries and their conjugates are real analytic wherever their normalizations are nonzero. For a branch of positive probability the pure state QFI and the Fisher information of a fixed measurement on it stay bounded as $\delta\to0$.
\end{theorem}

\begin{proof}
On a closed disk inside the domain of analyticity, let $h$ bound the norm of $H$. The terms in the exponential series are bounded by $h^k/k!$, so the series converges uniformly there. Its entries are analytic, and a finite matrix product preserves analyticity. Along the real axis the conjugate entries have convergent real parameter expansions as well. This proves the correlator statement, including division by a nonzero normalization. The first change is linear in $\delta$ when its coefficient is nonzero.

If the branch probability is positive at zero, the normalized state $|u\rangle$ has a bounded derivative $|u'\rangle$ nearby. Its QFI is at most $4\langle u'|u'\rangle$. For a measurement effect $E_x$ with probability $p_x=\langle u|E_x|u\rangle$, Cauchy--Schwarz gives $(p'_x)^2\le4p_x\langle u'|E_x|u'\rangle$. Summing over outcomes with positive probability bounds their total Fisher information even as an outcome probability tends to zero.
\end{proof}

The bound is at fixed $T$. It allows a slope that grows with $T$, as the consecutive gates of the stroboscopic sequence demonstrate.

For $T$ consecutive gates the amplitude contains $f(\omega^{2}T^{2})$, which differs from its linear part only when $\omega^{2}T^{2}\gtrsim1$. At $\Gamma=J$, $\omega^{2}\simeq2J\delta$, so the response is linear for $\delta\ll1/(2JT^{2})$. This is the known requirement that a spectral protocol must resolve the splitting \cite{Langbein2018,Wiersig2020}. The crossover in Sec.~\ref{sm:crossover} has the same origin.

As a further example we place the gate on one bond of a brickwork circuit. The open chain has $L=6$ qubits. One period applies a dual unitary two qubit gate \cite{Bertini2019,Nahum2018}
\begin{equation}
u=(v_1{\otimes}v_2)\exp[-i(\tfrac{\pi}{4}XX+\tfrac{\pi}{4}YY+J_{z}ZZ)](v_3{\otimes}v_4),
\end{equation}
with $J_z=0.31$ and fixed Haar random single qubit gates $v_i$, on the bonds $(0,1),(2,3),(4,5)$ and then on $(1,2),(3,4)$. It then applies $\id\oplus e^{-iH(\delta)}\oplus\id$ to the bond $(0,1)$, that is $e^{-iH}$ on the single excitation states $\{\ket{01},\ket{10}\}$ and the identity on $\ket{00}$ and $\ket{11}$, with $J=\Gamma=1$. This period is $W_\delta$ in Eq.~\eqref{eq:sm-toggling}. The input is a Haar random product state. We take the two point correlator $\bra{\psi_0}Z_0(T)Z_0\ket{\psi_0}$, with $Z_0(T)=(W_\delta^\dagger)^{T}Z_0W_\delta^{T}$, measured by an interferometer whose control qubit applies $Z_0$ before the evolution on one branch and after it on the other. With $\ket{\psi_T}=W_\delta^{T}\ket{\psi_0}$ and $\ket{\phi_T}=W_\delta^{T}Z_0\ket{\psi_0}$, its outcome $\pm1$ has the mean
\begin{equation}
C(\delta,T)=\frac{\mathrm{Re}\bra{\psi_T}Z_0\ket{\phi_T}}{\tfrac12\big(\braket{\psi_T|\psi_T}+\braket{\phi_T|\phi_T}\big)},
\end{equation}
and its Fisher information is $(\partial_\delta C)^{2}/(1-C^{2})$. At $T=5$ and at the EP, the change $|C(\delta)-C(0)|$ is linear in $\delta$. Over $10^{-3}\le\delta\le10^{-2}$ its fitted exponent has median $1.001$ over $150$ realizations, with interquartile range $0.998$ to $1.004$. The recipe is as follows. The random seed is $11$. Each realization draws one dual-unitary brick, used on every bond and every period, and a random product input. The fit uses six values of $\delta$, log-spaced from $10^{-3}$ to $10^{-2}$, and the derivative of $C$ is taken with a finite-difference step of $10^{-5}$. The medians hide a few outliers: $5$ of the $150$ realizations have $|e_C-1|>0.1$, where $e_C$ is the fitted exponent of $|C(\delta)-C(0)|$. In those realizations the quadratic term in $\delta$ is comparable to the linear one inside the fit window. This is analytic behavior, not a square root. The fitted exponent of the Fisher information in $\delta$ has median $0.004$, with interquartile range $-0.007$ to $0.014$, so it does not diverge. As the theorem requires, the square root appears only in the eigenvalue splitting.

\section{One qubit stroboscopic sensor: response and reference level}
\label{sm:conventions}

At the EP the generator $H_{0}$ is nilpotent, so $e^{-isH_{0}}$ is a polynomial in $s$ and every integral over the sequence reduces to a power of $T$.

\subsection{Model and theory}
\label{sm:algebra}

The minimal sensor is one qubit with the gate $G(\delta)=e^{-iH(\delta)}$ of Eq.~\eqref{eq:primer-H}. On unitary hardware $G$ is divided by a singular value bound and realized as the no jump block of a dilation (Sec.~\ref{sm:dilation}). Applying Eq.~\eqref{eq:sm-expH} to $TH$,
\begin{equation}
e^{-iTH}=f(T^{2}\omega^{2})\,\id-iT\,g(T^{2}\omega^{2})\,H,
\label{eq:eTH}
\end{equation}
with the entire functions $f$ and $g$ of Sec.~\ref{sm:scrambling}. The factor $g(x)=\sin\sqrt{x}/\sqrt{x}$ looks singular at $x=0$, but the singularity is removable: the branch point belongs to $\omega$ and not to the matrix.

At the EP, $H_{0}$ is nilpotent and $e^{-isH_{0}}=\id-isH_{0}$. The orthonormal Jordan frame is $|r\rangle=(1,-i)^{\mathsf T}/\sqrt2$ and $|j\rangle=(1,i)^{\mathsf T}/\sqrt2$, with
\begin{equation}
H_{0}|r\rangle=0,\qquad H_{0}|j\rangle=2iJ|r\rangle .
\label{eq:jordan}
\end{equation}
The two vectors are orthogonal, 
\begin{equation}
\langle r|j\rangle=\tfrac12(1+i^{2})=0,
\end{equation}
\noindent  so the Jordan frame is an orthonormal basis. This holds for the balanced gain and loss form of $H$ and simplifies the Gram determinants below. The state $|r\rangle$ is the dark eigenvector. The generator annihilates it, so its amplitude is unchanged by repeated gates. The state $|j\rangle$ is not an eigenvector, and $H_{0}$ moves it into $|r\rangle$ with amplitude $2iJ$. Repeated gates therefore transfer amplitude from $|j\rangle$ to $|r\rangle$ at a rate that grows linearly in $T$. Three identities follow from $H_0=J(X+iZ)$ and the Pauli algebra. For the first, $H_0X=J(\id+iZX)$ and $XH_0=J(\id+iXZ)$, and the sum is $2J\id$ because $ZX+XZ=0$. For the second, 
\begin{equation}
H_0XH_0=H_0(2J\id-H_0X)=2JH_0-H_0^{2}X=2JH_0,
\end{equation}
\noindent  using the first identity and $H_0^{2}=0$. For the third, 
\begin{equation}
H_0^{\dagger}H_0=J^{2}(X-iZ)(X+iZ)=J^{2}(2\id+i[X,Z])=2J^{2}(\id+Y),
\end{equation}
\noindent  since $[X,Z]=-2iY$. The results are
\begin{equation}
\{H_{0},X\}=2J\,\id,\qquad H_{0}XH_{0}=2JH_{0},\qquad H_{0}^{\dagger}H_{0}=2J^{2}(\id+Y).
\label{eq:ids}
\end{equation}

\subsection{Derivative of the stroboscopic propagator at the EP}
\label{sm:burst}

All parameters except $\delta$ are held fixed, so $\partial_\delta H=X$. The operating point is $\Gamma=J$, $\delta=0$, not a path $\Gamma=J+\delta$. We write $x=T^{2}\omega^{2}$, so that $dx/d\delta=2(J{+}\delta)T^{2}$. Differentiating Eq.~\eqref{eq:eTH} by the chain rule,
\begin{equation}
\partial_\delta e^{-iTH}=f'(x)\,\frac{dx}{d\delta}\,\id-iT\Big[g'(x)\,\frac{dx}{d\delta}\,H+g(x)\,X\Big].
\end{equation}
At the EP, $x=0$, $dx/d\delta=2JT^{2}$, $f'(0)=-\tfrac12$, $g'(0)=-\tfrac16$ and $g(0)=1$. The first term becomes $-\tfrac12(2JT^{2})\id=-JT^{2}\id$. The second becomes 
\begin{equation}
-iT[-\tfrac16(2JT^{2})H_0+X]=\tfrac{i}{3}JT^{3}H_0-iTX.
\end{equation}
\noindent  Adding them,
\begin{equation}
\partial_{\delta}e^{-iTH}\Big|_{\rm EP}=-JT^{2}\,\id+\frac{iJT^{3}}{3}H_{0}-iT\,X .
\label{eq:dburst}
\end{equation}
The same result follows from the Duhamel integral, which expresses the derivative of an exponential as one insertion of the perturbation at every time $s$,
\begin{equation}
\partial_{\delta}e^{-iTH}=-i\int_{0}^{T}e^{-i(T-s)H}\,X\,e^{-isH}\,ds .
\end{equation}
At the EP each propagator is linear, $e^{-isH_0}=\id-isH_0$, so the integrand is the polynomial
\begin{equation}
(\id-i(T{-}s)H_{0})\,X\,(\id-isH_{0})=X-i(T{-}s)H_{0}X-isXH_{0}-s(T{-}s)H_{0}XH_{0}.
\end{equation}
The integrals needed are $\int_0^T ds=T$, 
\begin{equation}
\int_0^T s\,ds=\int_0^T(T{-}s)\,ds=T^{2}/2
\end{equation}
\noindent  and $\int_0^T s(T{-}s)\,ds=T^{3}/6$. The two middle terms combine through $H_0X+XH_0=2J\id$, and the last uses $H_0XH_0=2JH_0$, so
\begin{equation}
\partial_{\delta}e^{-iTH}\Big|_{\rm EP}=-i\Big[TX-i\tfrac{T^{2}}{2}(2J\id)-\tfrac{T^{3}}{6}(2JH_0)\Big]=-iTX-JT^{2}\id+\tfrac{i}{3}JT^{3}H_0 ,
\end{equation}
which is Eq.~\eqref{eq:dburst}. The $T^{3}$ term is the double insertion $s(T{-}s)$. The factor $s(T{-}s)$ is the time available on both sides of an insertion at time $s$, during which the amplitude moves along the chain. In a Hermitian two level system the free propagators oscillate and this integral averages out, so the $T^{3}$ growth is specific to the nilpotent dynamics of an EP. It exists only because the excitation stays on the Jordan chain for the whole sequence. Any dynamics that removes it between gates makes the insertions add incoherently, and the response falls back to $\mathcal{O}(T)$.

Let the input be $\psi_{0}=a|r\rangle+b|j\rangle$ with complex $a,b$ and $|a|^{2}+|b|^{2}=1$, and let $\psi_T$ be the unnormalized survivor. The quadrature input of the Letter is the case $b\to ib$ with real $a,b$. Then
\begin{align}
\psi_{T}&=(a+2JTb)|r\rangle+b|j\rangle,\\
\partial_{\delta}\psi_{T}&=\Big[-JT^{2}a-\tfrac{2}{3}J^{2}T^{3}b+Tb\Big]|r\rangle+\Big[-JT^{2}b-Ta\Big]|j\rangle,
\label{eq:dpsiT}
\end{align}
The first line follows from $e^{-iTH_{0}}=\id-iTH_{0}$ and Eq.~\eqref{eq:jordan}: the term 
\begin{equation}
-iTH_{0}\,b|j\rangle=-iT(2iJ)b|r\rangle=2JTb|r\rangle
\end{equation}
\noindent  adds to the $|r\rangle$ component, and $|r\rangle$ itself is unchanged. The second line applies Eq.~\eqref{eq:dburst} to $\psi_0$ term by term. The term $-JT^{2}\psi_0$ gives $-JT^{2}(a|r\rangle+b|j\rangle)$. The term 
\begin{equation}
\tfrac{i}{3}JT^{3}H_0\psi_0=\tfrac{i}{3}JT^{3}(2iJb)|r\rangle=-\tfrac23J^{2}T^{3}b|r\rangle.
\end{equation}
\noindent  The term $-iTX\psi_0=T(b|r\rangle-a|j\rangle)$, since $X|r\rangle=-i|j\rangle$ and $X|j\rangle=i|r\rangle$.

The norm is 
\begin{equation}
\nrm{\psi_T}^{2}=|a+2JTb|^{2}+|b|^{2}=1+4J^{2}T^{2}|b|^{2}+4JT\,\mathrm{Re}(\bar ab),
\end{equation}
\noindent  using $|a|^{2}+|b|^{2}=1$. The overlap of the state with its derivative is dominated by the product of the $|r\rangle$ components, 
\begin{equation}
(2JT\bar b)(-\tfrac23J^{2}T^{3}b)=-\tfrac43J^{3}T^{4}|b|^{2}.
\end{equation}
\noindent  Thus the overlap is 
\begin{equation}
\langle\psi_T|\partial\psi_T\rangle=-\tfrac43J^{3}T^{4}|b|^{2}+\mathcal{O}(T^{3}),
\end{equation}
\noindent  so the click signal, the logarithmic derivative of the norm, is
\begin{equation}
\partial_{\delta}\ln\nrm{\psi_{T}}^{2}=\frac{2\,\mathrm{Re}\langle\psi_{T}|\partial\psi_{T}\rangle}{\nrm{\psi_{T}}^{2}}=-\tfrac23JT^{2}\big[1+\mathcal{O}(1/T)\big].
\label{eq:clicksig}
\end{equation}
The sign is negative because a positive $\delta$ detunes the doublet from the EP, which slows the transfer into $|r\rangle$ and lowers the probability of survival. The ratio of the leading terms is 
\begin{equation}
-\tfrac83J^{3}T^{4}|b|^{2}/(4J^{2}T^{2}|b|^{2})=-\tfrac23JT^{2}.
\end{equation}
\noindent  The magnitude is independent of the input at leading order, because the Jordan dynamics sends every input to $|r\rangle$ at the same rate.

The three terms of Eq.~\eqref{eq:dburst} have different roles. The term $-JT^{2}\id$ changes the norm but not the ray, so it carries information only in the click statistics. The term $-iTX$ is the bare signal, which grows linearly in $T$. The term $iJT^{3}H_{0}/3$ is the secular amplification.

\begin{figure}[ht]
\centering
\includegraphics[width=\linewidth]{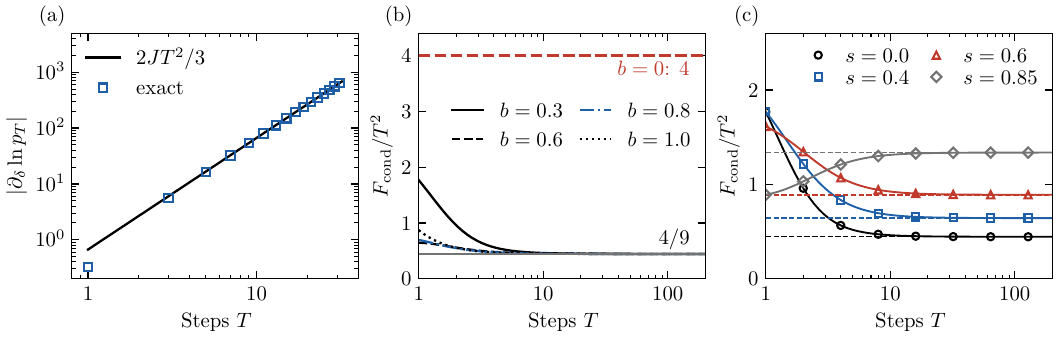}
\caption{\textbf{Single qubit at the EP} ($J=\Gamma=1$). (a)~Click signal $|\partial_\delta\ln p_T|$ for the input $a=0.6$, $b=0.8$: exact derivative (squares) and the large-$T$ form $\tfrac23JT^2$ of Eq.~\eqref{eq:clicksig} (line). (b)~Exact conditional QFI of Eq.~\eqref{eq:Fexact} divided by $T^2$ for several Jordan weights $b$. Every $b\neq0$ approaches $\tfrac49$ (grey line), while the eigenvector input $b=0$ gives $4$ at every $T$ (red dashed line). (c)~Conditional QFI per $T^2$ with a reference level of weight $s$ at fixed $b=0.3$: exact values (symbols), the exact law of Sec.~\ref{sm:refarm} (lines) and the limits $(4b^2+s^2)/(9b^2)$ stated in the Letter (dashed). The case $s=0$ is the qubit.}
\label{fig:laws}
\end{figure}

Figure~\ref{fig:laws}(a) shows the norm response. It enters the binary survival information multiplied by the survival odds, as shown in Fig.~2(c) of the Letter. Panel (b) shows that the limit $\tfrac49$ of the conditional QFI per $T^2$ is the same for every $b\neq0$, while the eigenvector input $b=0$ gives the different value $4$. The limits $T\to\infty$ and $b\to0$ therefore do not commute. Panel (c) shows that a reference level raises the coefficient of $T^2$ even when $b\neq0$, from $\tfrac49$ to $(4b^2+s^2)/(9b^2)$. The $T^4$ growth appears only at $b=0$ (Fig.~2(b) of the Letter).

We now evaluate the QFI of Eq.~\eqref{eq:qfi-gram}. In two dimensions its numerator is a single minor, $|\psi_r(\partial\psi)_j-\psi_j(\partial\psi)_r|^{2}$. The derivative norm follows from Eq.~\eqref{eq:dpsiT}. Its $|r\rangle$ component has the leading part $-\tfrac23J^{2}T^{3}b$, whose squared modulus is $\tfrac49J^{4}T^{6}|b|^{2}$, and the other parts are of lower order. So the leading terms are 
\begin{equation}
\langle\partial\psi|\partial\psi\rangle\simeq\tfrac49J^{4}T^{6}|b|^{2}
\end{equation}
\noindent  and 
\begin{equation}
\nrm{\psi}^{2}\simeq4J^{2}T^{2}|b|^{2},
\end{equation}
\noindent  whose product $\tfrac{16}{9}J^{6}T^{8}|b|^{4}$ equals 
\begin{equation}
|\langle\psi|\partial\psi\rangle|^{2}=(\tfrac43J^{3}T^{4}|b|^{2})^{2}.
\end{equation}
\noindent  The $T^{8}$ terms therefore cancel, and the $T^{7}$ terms cancel because 
\begin{equation}
\tfrac{16}{9}+\tfrac{48}{9}-\tfrac{64}{9}=0.
\end{equation}
\noindent  The cancellation is exact because the dominant $T^{3}$ part of $\partial\psi_T$ points along $|r\rangle$, parallel to $\psi_T$, and a parallel derivative changes the norm but not the ray. For the quadrature input $\psi_{0}=a|r\rangle+ib|j\rangle$ with real $a,b$ and $\tau=JT$, the components are $A=a+2iJTb$, $C=-JT^{2}a+ib(T-\tfrac23J^{2}T^{3})$ and $D=-Ta-iJT^{2}b$, so that $\psi=(A,ib)$ and $\partial\psi=(C,D)$. Multiplying out,
\begin{equation}
AD=(a+2iJTb)(-Ta-iJT^{2}b)=-Ta^{2}-iJT^{2}ab-2iJT^{2}ab+2J^{2}T^{3}b^{2},
\end{equation}
\begin{equation}
ibC=-iJT^{2}ab-b^{2}\big(T-\tfrac23J^{2}T^{3}\big).
\end{equation}
Subtracting, the $ab$ terms add to $-2iJT^{2}ab$, and the real parts give $-Ta^{2}+Tb^{2}+2J^{2}T^{3}b^{2}-\tfrac23J^{2}T^{3}b^{2}$. Hence
\begin{equation}
AD-ibC=T(b^{2}-a^{2})+\tfrac43J^{2}T^{3}b^{2}-2iJT^{2}ab .
\end{equation}
The real and imaginary parts are squared separately, and 
\begin{equation}
4J^{2}T^{4}a^{2}b^{2}=4\tau^{2}T^{2}a^{2}b^{2}
\end{equation}
\noindent  is rewritten with $a^{2}=1-b^{2}$. The squared modulus is
\begin{equation}
|AD-ibC|^{2}=\Big[T(b^{2}-a^{2})+\tfrac43J^{2}T^{3}b^{2}\Big]^{2}+4J^{2}T^{4}a^{2}b^{2}=\frac{T^{2}}{9}\big(16\tau^{4}b^{4}+12\tau^{2}b^{4}+12\tau^{2}b^{2}+36b^{4}-36b^{2}+9\big),
\end{equation}
and the norm is $\nrm{\psi}^{2}=1+4\tau^{2}b^{2}$. Multiplying by $4$ and dividing by $\nrm{\psi}^{4}$ gives the exact result
\begin{equation}
\Fcond(T)=\frac{4T^{2}\big(16\tau^{4}b^{4}+12\tau^{2}b^{4}+12\tau^{2}b^{2}+36b^{4}-36b^{2}+9\big)}{9\,(1+4\tau^{2}b^{2})^{2}}=\frac49T^{2}+\frac{1+3b^{2}}{9J^{2}b^{2}}+\mathcal{O}(T^{-2}).
\label{eq:Fexact}
\end{equation}
The expansion in the last step uses $(1+x)^{-2}=1-2x+3x^{2}+\dots$ with $x=1/(4\tau^{2}b^{2})$. The coefficient $\tfrac49=(2/3)^{2}$ does not depend on $a$ or $b$ and matches the click coefficient $\tfrac23J$. The expansion needs $JT|b|\gg1$. For $T\to0$ the formula gives the bare perturbation value $4T^{2}(a^{2}-b^{2})^{2}$, and the crossover to the asymptote occurs at $JT|b|\sim1$. For $J=1$ and $b=0.8$, the values used in Fig.~2 of the Letter, the deviation from $\tfrac49T^{2}$ is below $1\%$ for every $T\ge11$. For the bare qubit, $b=0$ gives $\Fcond=4T^{2}$ exactly, since $\psi_T=a|r\rangle$ and the scalar $-JT^{2}$ cancels from the ray.

The contraction $\tilde G=e^{-iH}/\sigma$ must have $\nrm{\tilde G}\le1$. At the EP this needs $\sigma\ge\sigma_0$, where $\sigma_0$ is the largest singular value of $e^{-iH_0}=\id-iH_{0}$. By Eq.~\eqref{eq:ids}, 
\begin{equation}
(\id-iH_0)^{\dagger}(\id-iH_0)=(1{+}2J^{2})\id+2JZ+2J^{2}Y.
\end{equation}
\noindent  This is a Hermitian matrix $c\,\id+\bm v\cdot\bm\sigma$ with $c=1+2J^{2}$ and $|\bm v|=2J\sqrt{1+J^{2}}$, so its eigenvalues are $c\pm|\bm v|$. The larger one is 
\begin{equation}
1+2J^{2}+2J\sqrt{1+J^{2}}=J^{2}+(1+J^{2})+2J\sqrt{1+J^{2}}=(J+\sqrt{1+J^{2}})^{2}.
\end{equation}
\noindent  Hence
\begin{equation}
\sigma_{0}=J+\sqrt{1+J^{2}},\qquad\ln\sigma_{0}=\mathrm{arcsinh}\,J .
\label{eq:sigma}
\end{equation}
A smaller value would violate $\nrm{\tilde G}\le1$, and a larger value lowers the success probability. So $\sigma_0$ is the least overhead for the dilation at $\delta=0$. It is not smooth in $\delta$ there (Sec.~\ref{sm:dilation}), so we use $\sigma=\eta\sigma_0$ with $\eta=1.05$, which multiplies $p_T$ by $\eta^{-2T}$. The factor $\sigma^{-T}$ is the same for all inputs, so it does not change the conditional state or $\Fcond$. The success probability is $p_T=\nrm{\psi_T}^{2}\sigma^{-2T}$, so $\partial_\delta\ln p_T$ equals Eq.~\eqref{eq:clicksig}, and the survive or fail Fisher information is
\begin{equation}
\Fclick=\frac{(\partial_\delta p_T)^{2}}{p_T(1-p_T)}=\frac{p_T}{1-p_T}\big(\partial_\delta\ln p_T\big)^{2}=\frac49J^{2}T^{4}\,\frac{p_T}{1-p_T}\big[1+\mathcal{O}(1/T)\big].
\label{eq:Fclick}
\end{equation}
Each trial has two outcomes, survival with probability $p_T$ and a jump with probability $1-p_T$, so the Fisher information of the outcome is the Bernoulli expression above. The signal $(\partial_\delta\ln p_T)^{2}\sim T^{4}$ is large, but $p_T$ is exponentially small for long sequences, and about $1/p_T$ trials are needed to see one survivor. Since $\nrm{\psi_T}^{2}\sim4J^{2}T^{2}|b|^{2}$, the envelope is $\Fclick\propto T^{6}\sigma^{-2T}$. Polynomial growth wins at small $T$ and exponential decay wins at large $T$. Its maximum over continuous $T$ is at
\begin{equation}
T^{*}=\frac{3}{\ln\sigma}=\frac{3}{\mathrm{arcsinh}\,J+\ln\eta},
\label{eq:Tstar}
\end{equation}
which is $3.23$ for $J=1$ and $\eta=1.05$ ($3.40$ for $\eta=1$). The second derivative of the logarithm, $-6/T^{2}$, is negative, so this is a maximum. For integer $T$ the two nearest integers are compared using the exact expression. A stronger coupling raises $\sigma$ and lowers $T^{*}$. For $J\to0$ and $\eta\to1$ the gate is nearly unitary, $T^{*}\simeq3/J$, and long sequences are cheap. For $J=1$ the exact maximum of $\Fclick$ over integer $T$ is at $T=3$, where $p_T=0.0906$ and $\Fclick=3.06$ (the continuous maximum is $3.08$ at $T=3.17$).

\subsection{Reference level}
\label{sm:refarm}

A coherent reference must be a state $|\Sigma\rangle$ orthogonal to the active doublet with $\partial_\delta G|\Sigma\rangle=0$. So at least $2+1=3$ dimensions are needed. The qutrit gate is $G_3=P_\Sigma+G(\delta)P_2$, with $P_2=\id-P_\Sigma$. The reference must not respond to $\delta$ and must not be touched by the EP dynamics, while the active doublet needs two dimensions for its Jordan chain. A single qubit has no such level, because after normalization its overall norm is not an observable of the ray. The same gate can be realized in two other ways. With two qubits, the EP doublet is placed in the single excitation states and the reference in $\ket{00}$,
\begin{equation}
G_{2q}(\delta)=\ket{00}\bra{00}+\ket{11}\bra{11}+W G(\delta)W^\dagger,\qquad W\ket0=\ket{01},\quad W\ket1=\ket{10}.
\label{eq:twoqubit}
\end{equation}
This is the gate $\id\oplus e^{-iH}\oplus\id$ of Sec.~\ref{sm:scrambling}. Alternatively, a path qubit $p$ carries the sensor qubit $q$ either through the gate or past it,
\begin{equation}
G_{pq}(\delta)=\ket0\bra0_p\otimes\id_q+\ket1\bra1_p\otimes G(\delta),
\label{eq:path}
\end{equation}
and the reference is $\ket0_p\ket\chi_q$ for a fixed state $\ket\chi$. In both cases a $\delta$ independent isometry $V$ maps the qutrit onto the states that are used: $V\ket\Sigma=\ket{00}$ and $V\ket k=W\ket k$ for two qubits, and $V\ket\Sigma=\ket0_p\ket\chi_q$ and $V\ket k=\ket1_p\ket k_q$ for the path. An isometry leaves the norm, $\langle\partial\psi|\partial\psi\rangle$ and $\langle\psi|\partial\psi\rangle$ unchanged, so $\Fcond$ and $\Fclick$ are identical in all three encodings. On unitary hardware the whole gate $G_3/\sigma$ must be dilated, so that the reference level is damped by the same constant as the sensing levels. A dilation of the sensing branch alone would realize $P_\Sigma+(G/\sigma)P_2$, a different gate in which the reference grows relative to the signal at every step.

Take 
\begin{equation}
\psi_{0}=s|\Sigma\rangle+a|r\rangle+ib|j\rangle
\end{equation}
\noindent  with real $s,a,b$ and $s^{2}+a^{2}+b^{2}=1$. The spectator amplitude $s$ has zero derivative, so $\psi=(s,A,ib)$ and $\partial\psi=(0,C,D)$, where $A,C,D$ are the components from Eq.~\eqref{eq:dpsiT}. The Gram determinant is a sum of minors, $G=s^{2}(|C|^{2}+|D|^{2})+|AD-ibC|^{2}$. The three parts are 
\begin{equation}
|C|^{2}=\tfrac49J^{4}T^{6}b^{2}+J^{2}T^{4}(a^{2}-\tfrac43b^{2})+T^{2}b^{2},
\end{equation}
\noindent  $|D|^{2}=J^{2}T^{4}b^{2}+T^{2}a^{2}$, and $|AD-ibC|^{2}$ from the previous section. To collect powers of $T$ the relation $s^{2}=1-a^{2}-b^{2}$ is used. For example, the coefficient of $T^{2}$ is 
\begin{equation}
s^{2}(a^{2}+b^{2})+(b^{2}-a^{2})^{2}=(a^{2}+b^{2})-(a^{2}+b^{2})^{2}+(b^{2}-a^{2})^{2}=(a^{2}+b^{2})-4a^{2}b^{2},
\end{equation}
\noindent  because 
\begin{equation}
(a^{2}+b^{2})^{2}-(b^{2}-a^{2})^{2}=4a^{2}b^{2}.
\end{equation}
\noindent  The other coefficients follow in the same way. The exact numerator is
\begin{equation}
G=T^{2}\big[(a^{2}+b^{2})-4a^{2}b^{2}\big]+J^{2}T^{4}\Big[s^{2}(1-s^{2})-\tfrac83s^{2}b^{2}+\tfrac43b^{2}+\tfrac43b^{4}\Big]+\tfrac49J^{4}T^{6}b^{2}(s^{2}+4b^{2}),
\end{equation}
and $\Fcond=4G/(1+4J^{2}T^{2}b^{2})^{2}$ for all $T$. The leading term is $\tfrac49J^{4}T^{6}b^{2}(s^{2}+4b^{2})$, and $\nrm{\psi}^{2}\simeq4J^{2}T^{2}b^{2}$, so at fixed $b\neq0$
\begin{equation}
\lim_{T\to\infty}\frac{\Fcond}{T^{2}}=\frac{4b^{2}+s^{2}}{9b^{2}} .
\end{equation}
For $s=0$ this reduces to $\tfrac49$, and for $s>0$ it is larger. The spectator beats against the active amplitude, whose norm grows as $2JTb$, and part of the information that a bare qubit carries only in the click statistics is moved into the ray \cite{ArvidssonShukur2020,Zhong2024,Yang2024}. Unitary dynamics cannot create such a $\delta$ dependent amplitude ratio.

At $b=0$ the state and derivative are $\psi_T=(s,a,0)$ and 
\begin{equation}
\partial_\delta\psi_T=(0,-JT^{2}a,-Ta),
\end{equation}
\noindent  so
\begin{equation}
\Fcond(T;b{=}0)=4T^{2}a^{2}\big(J^{2}T^{2}s^{2}+1\big).
\end{equation}
Writing $x=a^{2}$ and $s^{2}=1-x$, this is $4T^{2}x+4J^{2}T^{4}x(1-x)$. The parabola $x(1-x)$ has its maximum at $x=\tfrac12$. The $T^{4}$ term is largest for the balanced input $a^{2}=s^{2}=\tfrac12$, which gives $\Fcond=J^{2}T^{4}+2T^{2}$. For comparison, the same input with a unitary gate ($\Gamma=0$) gives $2T^{2}$, and a qubit with a unitary gate gives at most $4T^{2}$. The exact optimum at $b=0$ is $a^{2}=\min\{1,\tfrac12+1/(2J^{2}T^{2})\}$. The fixed $b$ formula should not be extended to $b\to0$, where the order of limits matters.

\section{Implementation: dilation and protocol}
\label{sm:dilation}

Let 
\begin{equation}
D=(\id-\tilde G^{\dagger}\tilde G)^{1/2}\ge0.
\end{equation}
\noindent  With one ancilla in $|0\rangle_a$, define
\begin{equation}
V_{\delta}\big(|\psi\rangle\otimes|0\rangle_{a}\big)=\big(\tilde G|\psi\rangle\big)\otimes|0\rangle_{a}+\big(D|\psi\rangle\big)\otimes|1\rangle_{a}.
\label{eq:dilation}
\end{equation}
This map preserves inner products. For any $\psi,\phi$,
\begin{equation}
\langle V\psi|V\phi\rangle=\langle\psi|\tilde G^{\dagger}\tilde G|\phi\rangle+\langle\psi|D^{\dagger}D|\phi\rangle=\langle\psi|\phi\rangle,
\end{equation}
because $|0\rangle_a$ and $|1\rangle_a$ are orthogonal and 
\begin{equation}
D^{\dagger}D=\id-\tilde G^{\dagger}\tilde G.
\end{equation}
\noindent  An isometry on a subspace extends to a unitary on the full space, and only the initialized columns enter the protocol. So it extends to a unitary (Sz.-Nagy dilation; see also Refs.~\cite{Hu2020,Gaikwad2022,Kosugi2022}). The condition $\tilde G^{\dagger}\tilde G\le\id$ is the only requirement for $D$ to exist. With $\sigma=\sigma_0=\nrm{G(0)}$ it holds at the EP and on the nearby oscillatory side. To work on both sides of the EP, one takes $\sigma$ slightly above the largest $\nrm{G(\delta)}$ in the sensing interval. This also keeps $D$ smooth in $\delta$; with $\sigma=\sigma_0$ exactly, $\id-\tilde G^\dagger\tilde G$ has a zero eigenvalue at $\delta=0$ and its square root is not smooth there. We use $\sigma=\eta\sigma_0$ with $\eta=1.05$. The conditional state does not depend on $\sigma$. The result $0$ on the ancilla applies $\tilde G$ to the system. The result $1$ is a jump and the trial is discarded. After $T$ steps the survivor is 
\begin{equation}
\tilde G^{T}\ket{\psi_0}=\psi_T/\sigma^{T}.
\end{equation}
\noindent  The same gate has been realized with NV centers and superconducting qubits \cite{Wu2019,Naghiloo2019,Chen2021,Dogra2021}.

The circuit of one stroboscopic sequence is Fig.~1 of the Letter. The same dilation $V_\delta$ acts on the system qubit and a fresh ancilla for $T$ consecutive periods. Each ancilla measurement gives the survival statistics, and the final system measurement gives the conditional state. The ancilla is reset and is not a coherent reference.

A unitary circuit cannot implement $e^{-iH}$ on the system alone, because $e^{-iH}$ changes the norm. The dilation moves the norm change into the ancilla, and postselecting on the no jump result turns the unitary $V_\delta$ into the non-unitary gate. The discarded trials are the price. Their fraction depends on $\delta$, which is why the click statistics carry information, and it sets the optimal sequence length of Sec.~\ref{sm:burst}.

Each trial has these steps.
\begin{enumerate}
\item Prepare the input state, with a spectator level if the state channel is used.
\item Apply $V_\delta$ and measure the ancilla, $T$ times in a row. Stop the trial at the first jump.
\item If the trial survives, measure the system in a fixed basis.
\end{enumerate}
Two readouts come from the same data. The click readout uses only the number of survivors. The state readout uses the measurement of the survivors. Section~\ref{sm:extra} gives the combined bound.

After $N$ trials with $n$ survivors, $\hat p_T=n/N$ estimates $p_T(\delta)$, and the click estimate is $\hat\delta=p_T^{-1}(\hat p_T)$, which is locally invertible because $\partial_\delta p_T\neq0$. The survivors give the conditional state channel. Both estimators are bounded as in Sec.~\ref{sm:extra}. The per-step jump probability is $1-\nrm{\tilde G\hat\psi_{s}}^{2}$ for the state $\hat\psi_s$ at step $s$, and the total survival probability is $p_T$.

\section{Higher order EPs and many qubit registers}
\label{sm:nqubits}

Embedding the same EP2 in a larger register does not change the information. For a $\delta$ independent isometry $V:\mathbb C^{2}\to(\mathbb C^{2})^{\otimes N_{\rm q}}$ and $P_\perp=\id-VV^\dagger$, the gate $P_\perp+Ve^{-iH}V^\dagger$ leaves every Gram quantity unchanged, as in Sec.~\ref{sm:refarm}, so $\Fcond$ and $\Fclick$ are the same. Product spectators factor out and add nothing. For $N_{\rm q}$ independent EP2 sensors with input $\hat\psi_T^{\otimes N_{\rm q}}$, the conditional information is $N_{\rm q}\Fcond^{(1)}$. If every sensor must survive, the click information is 
\begin{equation}
N_{\rm q}^{2}\,p_T^{N_{\rm q}-2}(\partial_\delta p_T)^{2}/(1-p_T^{N_{\rm q}}),
\end{equation}
\noindent  which is linear in $N_{\rm q}$ only when $p_T\to1$. At the working depth $T=3$ ($p_T=0.0906$) it falls with $N_{\rm q}$: it equals $3.06$, $1.02$, $4.7\times10^{-3}$ and $1.1\times10^{-7}$ for $N_{\rm q}=1,2,5,10$. If the flag of every sensor is recorded separately, the click information is instead $N_{\rm q}\Fclick$. Neither choice changes the power of $T$.

To change the power of $T$ the Jordan chain itself must be longer. Let $H_n=N+\delta B$, with $N^{n}=0$ and $N^{n-1}\neq0$. The Duhamel integral over the chain uses the Beta integral. The substitution $s=Tx$ gives
\begin{equation}
\int_0^T s^{n-1}(T{-}s)^{n-1}ds=T^{2n-1}\int_0^1x^{n-1}(1-x)^{n-1}dx=T^{2n-1}B(n,n)=T^{2n-1}\frac{[(n{-}1)!]^{2}}{(2n{-}1)!}.
\end{equation}
Because $N^{n}=0$, each free propagator is a polynomial of degree $n{-}1$, $e^{-isN}=\sum_{k<n}(-isN)^{k}/k!$, and the highest term in $T$ comes from $N^{n-1}$ on both sides of $B$. So the leading term of $\partial_\delta e^{-iTH_n}$ is
\begin{equation}
(-i)^{2n-1}\,\frac{T^{2n-1}}{(2n{-}1)!}\,N^{n-1}BN^{n-1}.
\end{equation}
This grows as $T^{2n-1}$ only if the perturbation closes the chain, $N^{n-1}BN^{n-1}\neq0$. The slope of the log survival probability grows as $T^{n}$ only if also $\mathrm{Re}[(-i)^{n}c_{B}]\neq0$, that is, if the amplitude changes the norm to first order. The first condition controls the growth of the derivative and of $\Fcond$. The second controls only the survival slope. Together,
\begin{equation}
N^{n-1}BN^{n-1}\neq0\quad\text{and}\quad\mathrm{Re}\big[(-i)^{n}c_{B}\big]\neq0,
\label{eq:chainclose}
\end{equation}
where $N^{n-1}BN^{n-1}=c_B N^{n-1}$. For $n=2$ this reproduces the $T^{3}$ term of Eq.~\eqref{eq:dburst}. For $n=3$ take $N=E_{12}+E_{23}$ and $B=iE_{31}$. Here $N^{2}=E_{13}$, so 
\begin{equation}
N^{2}BN^{2}=iE_{13}E_{31}E_{13}=iE_{13}\neq0
\end{equation}
\noindent  and $\mathrm{Re}[(-i)^{3}i]=-1$. The condition in Eq.~\eqref{eq:chainclose} fails if the perturbation couples only to a lower level of the chain, and then the power is smaller. The numerical figure below uses $B=e^{in\pi/2}|n\rangle\langle1|$, which equals $-iE_{31}$ for $n=3$. This opposite sign flips the sign of the log-norm slope and leaves $\Fcond$ unchanged.

\begin{figure}[ht]
\centering
\includegraphics[width=\textwidth]{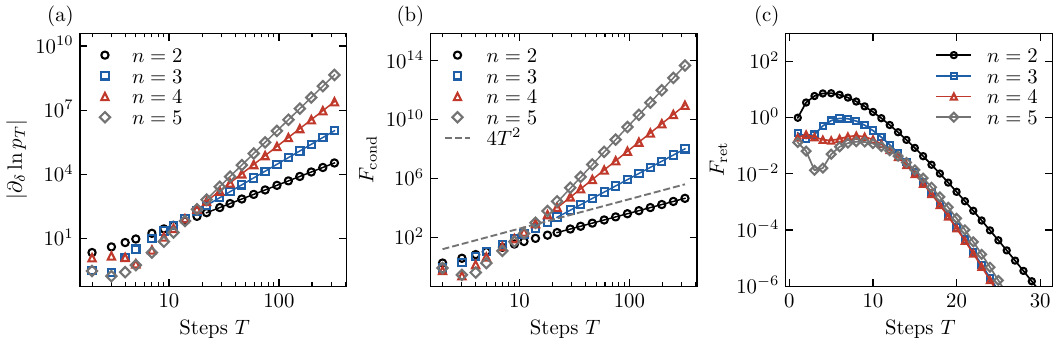}
\caption{\textbf{Higher order EPs.} Chains of order $n$ with the perturbation that closes the chain and the uniform input. (a)~Log norm slope, with lines proportional to $T^{n}$ drawn through the last point. (b)~Conditional QFI, with lines proportional to $T^{2(n-1)}$, and $4T^2$ (dashed) for $T$ uses of a unitary gate. (c)~Information per attempt, including the survival probability.}
\label{fig:higher}
\end{figure}

Figure~\ref{fig:higher} shows the chains of order $n=2$ to $5$, with $N=\sum_{q<n}|q\rangle\langle q{+}1|$, the perturbation $B=e^{in\pi/2}|n\rangle\langle1|$ that closes the chain, and the uniform input. Fits of the exact derivatives over $20\le T\le320$ give the exponents $2.00$, $3.00$, $4.01$ and $5.01$ for the log norm slope, as predicted, and $2.00$, $3.98$, $5.96$ and $7.93$ for the conditional QFI. The conditional QFI therefore grows as $T^{2(n-1)}$, even without a reference level. The reason is the same as for $n=2$. The leading part of $\partial_\delta\psi_T$, of order $T^{2n-1}$, is parallel to $\psi_T\propto T^{n-1}$ and changes only the norm. The next part, $N^{n-2}BN^{n-1}\psi_0$ of order $T^{2n-2}$, is orthogonal to it and turns the ray at a rate proportional to $T^{n-1}$. The fitted exponents lie slightly below the integers because the fit window starts at $T=20$. The local exponents between $T=251$ and $T=320$ are $2.000$, $3.999$, $5.999$ and $7.998$. We have checked this law numerically for $n\le5$ and have not proved it in general. From $n=3$ on it exceeds the $4T^2$ of $T$ uses of a unitary gate whose perturbation has unit norm. The prefactor falls quickly with $n$, however: the conditional QFI equals $0.44\,T^2$, $1.0\times10^{-2}\,T^4$, $9.1\times10^{-5}\,T^6$ and $4.4\times10^{-7}\,T^8$ at $T=320$.

The cost appears in the information per attempt. A step of the dilated gate is $e^{-iN}/\sigma_n$ with $\sigma_n=\eta\nrm{e^{-iN}}$, which grows with $n$ ($1.70$, $2.10$, $2.34$ and $2.48$ for $\eta=1.05$). The information per attempt $F_{\rm ret}=\Fclick+p_T\Fcond$ reaches its largest value $7.3$, $0.94$, $0.25$ and $0.14$ for $n=2$ to $5$, at $T=5$, $6$, $2$ and $8$ [Fig.~\ref{fig:higher}(c)]. A longer chain therefore raises the power of $T$ in both records but lowers the information per attempt, for these inputs. Such a chain can be stored in the single excitation states of $n$ qubits, as described below.

The same powers appear for a dark input. Take the chain of length $m$
\begin{equation}
\mathcal J_m=\kappa\sum_{q<m}|q\rangle\langle q{+}1|
\end{equation}
\noindent  in the single excitation states of $N_{\rm q}$ qubits, and $B_\phi=e^{i\phi}|m\rangle\langle1|$. The dark state $|1\rangle$ is stationary at $\delta=0$, and
\begin{equation}
\partial_\delta e^{-iTH_m}\big|_{\delta=0}|1\rangle=-ie^{i\phi}\sum_{k=0}^{m-1}\frac{(-i\kappa)^{k}T^{k+1}}{(k{+}1)!}|m{-}k\rangle,
\end{equation}
so 
\begin{equation}
\partial_\delta\ln\nrm{e^{-iTH_m}|1\rangle}^{2}=\dfrac{2\kappa^{m-1}T^{m}}{m!}\mathrm{Re}[(-i)^{m}e^{i\phi}],
\end{equation}
\noindent  which is largest for $\phi=m\pi/2$. This gives $\Fclick\propto T^{2m}p_T/(1-p_T)$ and, with a balanced reference level, $\Fcond\propto T^{2m}$, with the leading terms
\begin{equation}
m=2:\ \ \Fcond^{\rm ref}=\tfrac{\kappa^{2}}{4}T^{4},\qquad m=3:\ \ \Fcond^{\rm ref}=\tfrac{\kappa^{4}}{36}T^{6}.
\end{equation}
A link that does not reach the top of the chain gives a smaller power. The power of $T$ is therefore set by the length of the chain that the perturbation closes, and not by the number of qubits that store it.

\section{Petermann factor and the region away from the EP}
\label{sm:petermann}

\subsection{Petermann factor of the stroboscopic propagator}

The Petermann factor of a non-Hermitian matrix with two eigenvectors is 
\begin{equation}
K=1/(1-|\langle\vhat_{+}|\vhat_{-}\rangle|^{2}),
\end{equation}
\noindent  where $\vhat_\pm$ are the normalized eigenvectors. It equals one for orthogonal eigenvectors and diverges when they coincide. The eigenvectors of $H$ at $\pm\omega$ are 
\begin{equation}
r_\pm=(J{+}\delta,\ \pm\omega-i\Gamma)^{\mathsf T},
\end{equation}
\noindent  as one checks by multiplying $H$ onto $r_\pm$. For $\Gamma=J$ the norms and overlap are 
\begin{equation}
\nrm{r_\pm}^{2}=(J{+}\delta)^{2}+\omega^{2}+J^{2}=2J^{2}+4J\delta+2\delta^{2}
\end{equation}
\noindent  and 
\begin{equation}
\langle r_{+}|r_{-}\rangle=2J^{2}-2iJ\omega.
\end{equation}
\noindent  Since $J^{2}+\omega^{2}=(J{+}\delta)^{2}$ and 
\begin{equation}
2J^{2}+4J\delta+2\delta^{2}=2(J{+}\delta)^{2},
\end{equation}
\noindent  the squared overlap is $4J^{2}(J{+}\delta)^{2}/[4(J{+}\delta)^{4}]$, and for $\delta>0$ a direct calculation gives 
\begin{equation}
|\langle\vhat_{+}|\vhat_{-}\rangle|^{2}=J^{2}/(J{+}\delta)^{2}
\end{equation}
\noindent  and
\begin{equation}
K=\frac{1}{1-|\langle\vhat_{+}|\vhat_{-}\rangle|^{2}}=\frac{(J{+}\delta)^{2}}{\omega^{2}}\;\longrightarrow\;\frac{J}{2|\delta|}.
\label{eq:Knonburst}
\end{equation}
On the amplifying side, $\delta<0$, the leading term $J/(2|\delta|)$ is the same, but $\omega^{2}\to-\gamma^{2}$ cannot be substituted into Eq.~\eqref{eq:Knonburst}, because it would give a negative $K$. The two eigenvectors then have different lengths and a separate calculation gives $K=J^{2}/\gamma^{2}$, which is positive and tends to $J/(2|\delta|)$ because $\gamma^{2}\simeq2J|\delta|$.

For any series $f$ and eigenvector $r$, $f(H)r=f(\lambda)r$. So $e^{-iTH}$ has the same eigenvectors as $H$ and the same $K$ for every $T$. The stroboscopic sequence enlarges the signal, not the noise.

Differentiating 
\begin{equation}
e^{-iTH}=e^{-iT\omega}P_{+}+e^{iT\omega}P_{-},
\end{equation}
\noindent  with 
\begin{equation}
\partial_\delta\omega=(J{+}\delta)/\omega
\end{equation}
\noindent  and 
\begin{equation}
\partial_\delta P_\pm=\pm\tfrac12\big(X/\omega-(J{+}\delta)H/\omega^{3}\big),
\end{equation}
\noindent  gives an eigenvalue term and an eigenvector term. The first is $-iT\omega'(e^{-iT\omega}P_{+}-e^{iT\omega}P_{-})$ and the second is 
\begin{equation}
e^{-iT\omega}\partial_\delta P_{+}+e^{iT\omega}\partial_\delta P_{-}.
\end{equation}
\noindent  The coefficient of $H$ in their sum is
\begin{equation}
-i(J{+}\delta)\Big[\frac{T\cos T\omega}{\omega^{2}}-\frac{\sin T\omega}{\omega^{3}}\Big]\;\xrightarrow{\ \delta\to0\ }\;\frac{iJT^{3}}{3},
\end{equation}
because $T/\omega^{2}$ cancels exactly and $-(T^{3}/2-T^{3}/6)$ remains. This is the secular term of Eq.~\eqref{eq:dburst}. The expansion uses 
\begin{equation}
\cos T\omega=1-T^{2}\omega^{2}/2+\dots
\end{equation}
\noindent  and 
\begin{equation}
\sin T\omega=T\omega-T^{3}\omega^{3}/6+\dots.
\end{equation}
\noindent  The finite remainder is the amplification of the stroboscopic sequence, and it is not a Petermann effect.

In a spectral readout the estimate $|\partial_\delta\omega|^{2}/K$ stays finite because both factors scale as $1/|\delta|$. A phase proportional to $T\omega$ would multiply this ratio by $T^2$. The precision of the stroboscopic sensor is instead set by the binomial statistics of the survival record and by the QFI of the survivors, as discussed in the Letter.

\subsection{Off the EP}
\label{sm:offep}

\label{sm:crossover}
On the amplifying side, with 
\begin{equation}
\gamma^{2}=\Gamma^{2}-(J{+}\delta)^{2},
\end{equation}
\noindent  the eigenstate limit of the conditional information at large $T$ is
\begin{equation}
F_{\infty}=\frac{1}{\gamma^{2}}\;\xrightarrow{\ \Gamma=J,\ \delta\to0^{-}\ }\;\frac{1}{2J|\delta|}.
\end{equation}
At large $T$ the sequence projects onto the dominant eigenvector of $H$, so the information approaches that of this eigenvector. It follows from the dominant eigenvector 
\begin{equation}
u=(J{+}\delta,\ i(\gamma-\Gamma))^{\mathsf T}
\end{equation}
\noindent  with $\nrm{u}^{2}=2\Gamma(\Gamma-\gamma)$. The factor $i$ in the second entry is needed for $Hu=i\gamma u$. It is a fixed unitary change of the second component, so $\nrm{u}$ and the QFI below do not depend on it. The QFI of an eigenvector is 
\begin{equation}
F_{\infty}/4=[(\gamma-\Gamma)-(J{+}\delta)\gamma']^{2}/\nrm{u}^{4}
\end{equation}
\noindent  with $\gamma'=-(J{+}\delta)/\gamma$. Inserting these gives $F_{\infty}/4=1/(4\gamma^{2})$. At the EP, $\gamma^{2}\simeq2J|\delta|$. Setting $\tfrac49T^{2}=1/(2J|\delta|)$ gives the crossover $|\delta_\times|=9/(8JT^{2})$ stated in the Letter, which is plotted in Fig.~3 there. The eigenstate branch can be resolved only if $\gamma T\gtrsim1$, which is $|\delta|\gtrsim1/(2JT^{2})$, of the same order as $|\delta_\times|$. A plateau should therefore not be read as the EP singularity unless $|\delta|>|\delta_\times|$ has been checked.

\label{sm:fringe}
On the oscillatory side, $q=J{+}\delta_0>\Gamma$, the gap is real, $\Omega=\sqrt{q^{2}-\Gamma^{2}}$, and $\theta=\Omega T$. The stroboscopic sequence is a postselected Ramsey interferometer \cite{Ramsey1950,Degen2017}. Writing the survivor as 
\begin{equation}
\psi_T=(-i\,\mu\sin\theta/\Omega+\alpha\cos\theta)e_1+\beta\cos\theta\,e_2
\end{equation}
\noindent  where, at the working point, $\mu=\nrm{H\psi_0}$, $e_1=H\psi_0/\mu$, $\alpha=\langle e_1|\psi_0\rangle$, and $\beta e_2=\psi_0-\alpha e_1$ with $\beta\ge0$ and $\nrm{e_2}=1$. This follows from $e^{-iTH}=\cos\theta\,\id-i\,(\sin\theta/\Omega)H$. Using the Gram minor and neglecting the dependence of $\mu$, $\alpha$ and $\beta$ on $\delta$, the determinant is $-i\,q\mu\beta(\theta-\sin\theta\cos\theta)/\Omega^{3}$ and
\begin{equation}
F(\theta,T)\simeq\frac{4q^{2}\mu^{2}\beta^{2}(\theta-\sin\theta\cos\theta)^{2}}{\Omega^{6}\Big[\big|-i\tfrac{\mu\sin\theta}{\Omega}+\alpha\cos\theta\big|^{2}+\beta^{2}\cos^{2}\theta\Big]^{2}}.
\label{eq:fringe}
\end{equation}
At the nodes $\theta=k\pi$ the propagator is $\pm\id$, the norm is one, and the envelope is $4q^{2}\mu^{2}\beta^{2}T^{6}/(k\pi)^{4}$. This value is exact; a direct numerical evaluation reproduces it to $10^{-8}$ at $T=10$, $40$ and $80$. Away from the nodes Eq.~\eqref{eq:fringe} is an approximation. For the input $\psi_0\propto(1,0.3i)^{\mathsf T}$ it is within $3.1\%$ of the exact QFI at $T=40$ and $\theta=1.3$. The global maximum is a dark fringe at $\theta=k\pi+x^{*}$ with $x^{*}=k\pi\,\mathrm{Im}\,\alpha/(\mu T)$, where the denominator is smallest and
\begin{equation}
F^{*}\to\frac{4q^{2}\mu^{2}\beta^{2}T^{6}}{\pi^{4}\big[(\mathrm{Re}\,\alpha)^{2}+\beta^{2}\big]^{2}}\qquad(k=1).
\end{equation}
The maximum and its position agree with a direct maximization of the exact QFI to $1.02\%$ at $T=160$ and $0.3\%$ at $T=640$, and the maximum grows as $T^{6}$ (fitted exponent $5.97$ from a fit over three depths in $40\le T\le160$). The fringe is a property of the conditional state. It comes from the interference of a growing and an oscillating component, and the best working point is a dark fringe, where the survivor has almost no component along $H\psi_0$ (overlap $0.019$ at $T=40$ and $0.005$ at $T=160$ for this input). The survivor is not orthogonal to the unperturbed state: their overlap is $0.87$. The $T^{6}$ growth holds for the envelope over working points. The working point $\delta_0\simeq\pi^{2}/(2T^{2})$ moves toward the EP as $T$ grows ($4.6\times10^{-2}$, $3.0\times10^{-3}$ and $1.9\times10^{-4}$ at $T=10,40,160$). At a fixed working point the exact QFI at the node grows only as $T^{2}$. The survival probability at the fringe is very small and is not included in $F^{*}$.

\section{Resource accounting and saturation}
\label{sm:extra}

Three counters appear: the number $T$ of coherent uses of the gate in one sequence, the number $\nu_{\rm s}$ of surviving trials, and the number $\nu$ of attempts.

At fixed $T$ and fixed survivor number, the bare qubit has $\Fcond\simeq\tfrac49T^{2}$, so $\Delta\delta\ge3/(2T\sqrt{\nu_{\rm s}})$. This is Heisenberg scaling in $T$ \cite{Giovannetti2004,Giovannetti2011}. With a reference level, $\Fcond=J^{2}T^{4}+2T^{2}$ and $\Delta\delta\sim1/(JT^{2}\sqrt{\nu_{\rm s}})$, while the same reference with unitary gates gives $2T^2$. The $T^{4}$ here counts coherent uses of the gate within one sequence and is not an improvement of the sample size scaling. It is paid for by the postselection probability.

Attempts that fail also carry information. The information retained per attempt is $F_{\rm ret}=\Fclick+p_T\Fcond$. Its bound by the information of the full dilated state is derived in Sec.~\ref{sm:resource-chain} below. The postselected $T^{4}$ is the information of a rare event, which $F_{\rm ret}$ counts with the weight $p_T$, so it does not violate the bound on the full state \cite{ArvidssonShukur2020,Zhong2024,Yang2024}. The rate per period $[p_T\Fcond+\Fclick]/T$ has the envelope $T^{5}\sigma^{-2T}$, with maximum at $T=5/(2\ln\sigma)=2.69$ for $J=1$ and $\eta=1.05$. For the parameters used, the exact rate is $0.51$, $1.23$, $1.15$ and $0.70$ at $T=1,2,3,4$: it peaks at $T=2$ and decreases above it. The information per attempt $F_{\rm ret}$ itself is largest at $T=3$, where it equals $3.46$.

If the time of the first jump is also read, which the protocol allows because the ancilla is measured after every gate, the failed attempts carry more information than $\Fclick$. For the qubit of Fig.~2 of the Letter, the Fisher information of the record (jump time or survival) is $3.57$ at $T=3$ and $4.71$ at $T=10$, against $\Fclick=3.06$ and $0.0094$. Adding the best final measurement on the survivors gives $3.97$ at $T=3$, to be compared with $F_{\rm ret}=3.46$. These values are allowed by $F_{\rm accessible}$ in Eq.~(11) of the Letter. They are not included in $F_{\rm ret}$.

Under the stroboscopic evolution the normalized state converges to $|r\rangle$, with $\psi_T=(a+2iJTb)|r\rangle+ib|j\rangle$ and $\nrm{\psi_T}\simeq2JT|b|$. Dividing by the norm, 
\begin{equation}
\psi_T/\nrm{\psi_T}=e^{i\varphi}|r\rangle+\mathcal{O}(1/T)
\end{equation}
\noindent  with a phase $\varphi$ that does not matter for expectation values. Local expectation values saturate at $\langle r|O|r\rangle+\mathcal{O}(1/T)$, at the working point. The derivative with respect to the signal is a separate quantity and can still grow with $T$. For example, for the input $a=0.6$, $b=0.8$ of Fig.~2 of the Letter, $\langle Z\rangle\to\langle r|Z|r\rangle=0$, while
\begin{equation}
\partial_\delta\langle Z\rangle=-5.33,\ -21.3,\ -85.3
\end{equation}
\noindent  at $T=8,32,128$, which is $-2T/3$ to the digits shown.

\subsection{Derivation of Eq.~(11) of the Letter}
\label{sm:resource-chain}

The chain to be shown is
\begin{equation}
F_{\rm ret}\le F_{\rm accessible}\le F_{\rm dil}\le 4T^{2}\,\nrm{\partial_\delta W_\delta}^{2}.
\label{eq:resource-chain}
\end{equation}
The last factor gives the constant $c=4\nrm{\partial_\delta W_\delta}^{2}$ of Eq.~(11). We take the three inequalities in turn.

\runin{Setting}
Since the ancilla always starts in $|0\rangle_a$, one period acts on the system through the isometry of Eq.~\eqref{eq:dilation},
\begin{equation}
W_\delta|\psi\rangle=\tilde G|\psi\rangle\otimes|0\rangle_a+D|\psi\rangle\otimes|1\rangle_a,\qquad W_\delta^{\dagger}W_\delta=\id .
\end{equation}
Each period uses a fresh ancilla. After $T$ periods the system and all ancillas are in the pure normalized state
\begin{equation}
|\Psi_T\rangle=W^{(T)}\cdots W^{(1)}|\psi_0\rangle ,
\end{equation}
where $W^{(t)}$ is $W_\delta$ acting on the system and the $t$-th ancilla and leaving the others alone. Every $W^{(t)}$ preserves lengths. Its QFI is
\begin{equation}
F_{\rm dil}=4\big(\langle\partial_\delta\Psi_T|\partial_\delta\Psi_T\rangle-|\langle\Psi_T|\partial_\delta\Psi_T\rangle|^{2}\big).
\end{equation}

\runin{First inequality, $F_{\rm ret}\le F_{\rm accessible}$}
$F_{\rm ret}$ is the Fisher information of the record ``no jump, then the optimal final measurement on the survivor, or jump''. Its outcomes have probabilities $1-p_T$ and $p_T\,q_m(\delta)$, where $q_m$ are the outcome probabilities of the final measurement. The chain rule for the Fisher information gives $\Fclick+p_T\Fcond$ when the final measurement is optimal at the working point. $F_{\rm accessible}$ is the information of the richest record the experiment can read, for example the time of the first jump or a measurement of the failed branches. Every coarser record is made by lumping outcomes of a finer one. For two outcomes with probabilities $x,y$ and slopes $\alpha=\partial_\delta x$, $\beta=\partial_\delta y$,
\begin{equation}
\frac{\alpha^{2}}{x}+\frac{\beta^{2}}{y}-\frac{(\alpha+\beta)^{2}}{x+y}=\frac{(\alpha y-\beta x)^{2}}{xy\,(x+y)}\ge0 ,
\end{equation}
so lumping never raises the information.

\runin{Second inequality, $F_{\rm accessible}\le F_{\rm dil}$}
Measuring an ancilla in the middle of the run gives the same statistics as measuring it at the end, because no later gate acts on it. So every record is one measurement on the pure state $|\Psi_T\rangle$. For any measurement on a state, the classical Fisher information of its outcomes is at most the QFI of the state \cite{Braunstein1994,Paris2009}.

\runin{Third inequality, $F_{\rm dil}\le4T^{2}\nrm{\partial_\delta W_\delta}^{2}$}
Dropping the nonnegative term $|\langle\Psi_T|\partial_\delta\Psi_T\rangle|^{2}$ gives $F_{\rm dil}\le4\nrm{\partial_\delta\Psi_T}^{2}$. The product rule for $T$ factors gives
\begin{equation}
\partial_\delta|\Psi_T\rangle=\sum_{t=1}^{T}W^{(T)}\cdots W^{(t+1)}\,\big(\partial_\delta W^{(t)}\big)\,W^{(t-1)}\cdots W^{(1)}|\psi_0\rangle .
\end{equation}
The factors to the left of $\partial_\delta W^{(t)}$ keep lengths, and the vector to its right has length $1$. With the triangle inequality and $\nrm{Av}\le\nrm{A}\,\nrm{v}$,
\begin{equation}
\nrm{\partial_\delta\Psi_T}\le\sum_{t=1}^{T}\nrm{\partial_\delta W_\delta}=T\,\nrm{\partial_\delta W_\delta},
\end{equation}
and squaring gives Eq.~\eqref{eq:resource-chain}. Here $\nrm{\partial_\delta W_\delta}$ is the operator norm of the $4\times2$ matrix $\partial_\delta W_\delta$ (the blocks $\partial_\delta\tilde G$ and $\partial_\delta D$ stacked). It does not depend on $T$.

\runin{When the bound is finite}
The constant $c$ is finite only if $\partial_\delta D$ is bounded on the sensing interval. This needs $\sigma>\sup\nrm{G}$ in $\tilde G=G/\sigma$, as noted below Eq.~\eqref{eq:dilation}. At $\sigma=\sigma_0=\nrm{G(0)}$ the matrix $\id-\tilde G^{\dagger}\tilde G$ has a zero eigenvalue at $\delta=0$, and numerically $\sqrt{\delta}\,\nrm{\partial_\delta D}\to0.343$ for $J=\Gamma=1$, so $\nrm{\partial_\delta W_\delta}$ diverges as $\delta\to0^{+}$. The conditional state does not depend on $\sigma$, and $p_T$ changes only through the factor $\sigma^{-2T}$. The numbers of the Letter use $\sigma=1.05\,\sigma_0$, so the bound covers them. It does not hold at $\sigma=\sigma_0$, and $c$ grows as $\sigma\to\sigma_0$.

\runin{Check}
For $J=\Gamma=1$ and $\sigma=1.05\,\sigma_0$, the choice used in the Letter, we find $\max|W^{\dagger}W-\id|<10^{-15}$ and $\nrm{\partial_\delta W_\delta}=0.9935$ at $\delta=0$ (largest value $1.051$ over $|\delta|\le0.05$), so $c\simeq3.95$. For the input $a=0.6$, $b=0.8$ at $\delta=0$, summing over all $2^{T}$ ancilla records gives $F_{\rm dil}=6.555$ at $T=3$ and $7.874$ at $T=5$, below the bounds $35.5$ and $98.7$. In a random test with $\sigma/\sigma_0\in\{1.02,1.05,1.3\}$, $\delta\in\{-0.05,0,0.05\}$, $T\le7$ and random complex inputs (including $b=0$), we always found $F_{\rm ret}\le F_{\rm dil}\le4T^{2}\nrm{\partial_\delta W_\delta}^{2}$. The largest ratio $F_{\rm dil}/(4T^{2}\nrm{\partial_\delta W_\delta}^{2})$ was $0.96$. The bound is tight at $T=1$ and loose at larger $T$. It fixes the power of $T$, not the prefactor. The constant is an upper bound, not an estimate of $F_{\rm dil}$.

\bibliographystyle{apsrev4-2}
\bibliography{references}